\documentclass[a4paper,onecolumn,superscriptaddress,unpublished]{quantumarticle}

\pdfoutput=1

\usepackage[T1]{fontenc}
\usepackage[english]{babel} 
\usepackage[utf8]{inputenc}

\usepackage[table,dvipsnames]{xcolor}
\usepackage{hyperref}
\usepackage{amsmath,amssymb,mathtools,amsthm,dsfont,mathrsfs}
\usepackage{graphicx}
\usepackage{subcaption}
\usepackage{bbm}

\usepackage{easybmat} 

\usepackage{xparse}
\usepackage{algorithm}
\usepackage{algpseudocode}

\usepackage[numbers,sort&compress]{natbib}
\usepackage{booktabs}
\usepackage[normalem]{ulem} 
\usepackage{enumitem}

\usepackage[capitalise]{cleveref}
\crefname{equation}{Eq.}{Eqs.}
\Crefname{equation}{Equation}{Equations}
\crefname{figure}{Fig.}{Figs.}
\Crefname{figure}{Figure}{Figures}
\crefname{subfigure}{Fig.}{Figs.}
\Crefname{subfigure}{Figure}{Figures}
\crefname{section}{Sec.}{Secs.}
\Crefname{section}{Section}{Sections}
\crefname{appendix}{Appendix}{Appendices}
\Crefname{appendix}{Appendix}{Appendices}
\crefname{lemma}{Lemma}{Lemmas}
\Crefname{lemma}{Lemma}{Lemmas}
\crefname{theorem}{Theorem}{Theorems}
\Crefname{theorem}{Theorem}{Theorems}
\crefname{proposition}{Proposition}{Propositions}
\Crefname{proposition}{Proposition}{Propositions}
\crefname{definition}{Definition}{Definitions}
\Crefname{definition}{Definition}{Definitions}
\crefname{remark}{Remark}{Remarks}
\Crefname{remark}{Remark}{Remarks}

\newcommand{\krav}{\mathcal{K}}
\newcommand{\DQI}{\mathrm{DQI}}
\newcommand{\prange}{\mathrm{Prange}}
\newcommand{\Ai}{\operatorname{Ai}}
\newcommand{\He}{\operatorname{He}}

\newtheorem{theorem}{Theorem}

\newtheorem{lemma}[theorem]{Lemma}
\newtheorem{proposition}[theorem]{Proposition}

\theoremstyle{definition}
\newtheorem{remark}{Remark}

\renewcommand{\i}{\ensuremath\mathrm{i}}

\DeclareMathOperator*{\argmax}{arg\max}

\NewDocumentCommand\Cl{mg}{
    \ensuremath{\mathrm{Cl}_{#1}\IfNoValueTF{#2}{}{(#2)}}%
}
\NewDocumentCommand\HW{mg}{
    \ensuremath{\mathrm{HW}_{#1}\IfNoValueTF{#2}{}{(#2)}}%
}

\newcommand{\RR}{\mathbb{R}}

\newcommand{\ZZ}{\mathbb{Z}}
\newcommand{\NN}{\mathbb{N}}
\newcommand{\1}{\mathds{1}}

\newcommand{\FF}{\mathbb{F}}

\newcommand{\argdot}{{\,\cdot\,}}
\renewcommand{\vec}[1]{\boldsymbol{#1}}

\newcommand{\T}{\intercal} 

\newcommand{\myleft}{\mathopen{}\mathclose\bgroup\left}
\newcommand{\myright}{\aftergroup\egroup\right}

\DeclarePairedDelimiterX\Set[1]\{\}{%
	
	#1
}

\newcommand{\abs}[1]{\left \vert #1 \right\vert}

\newcommand{\norm}[1]{\left\Vert #1 \right\Vert} 
\newcommand{\iiiNorm}[1]{{\left\vert\kern-0.25ex\left\vert\kern-0.25ex\left\vert #1 
    \right\vert\kern-0.25ex\right\vert\kern-0.25ex\right\vert}}

\newcommand{\ket}[1]{\left.\left|{#1}\right.\right\rangle}

\theoremstyle{definition}
\newtheorem{problem}{Problem}
\crefname{problem}{Problem}{Problems}
\Crefname{problem}{Problem}{Problems}

\usepackage[nolist]{acronym}

\newacro{DQI}{decoded quantum interferometry}
\newacro{OPI}{optimal polynomial intersection}

\newcommand{\tuhh}{Hamburg University of Technology, Institute for Quantum Inspired and Quantum Optimization, Hamburg, Germany}
\newcommand{\turin}{Politecnico di Torino, Italy}
\newcommand{\equalcontribution}{These authors contributed equally to this work.}

\title{Finite-size performance of\newline decoded quantum interferometry}

\author{Amir Sasanfar}
\affiliation{\equalcontribution}
\affiliation{\turin}
\email{amir.sasanfar@studenti.polito.it}

\author{Daniel Heineken}
\affiliation{\equalcontribution}
\affiliation{\tuhh}
\email{daniel.heineken@tuhh.de}

\author[MK]{Martin Kliesch}
\affiliation{\tuhh}

\begin{document}
\maketitle
\hypersetup{
	pdftitle={Finite-size performance of decoded quantum interferometry},
	pdfauthor={Amir Sasanfar; Daniel Heineken; Martin Kliesch},
	pdfsubject={Quantum algorithms; quantum optimization},
	pdfkeywords={decoded quantum interferometry; DQI; max-LINSAT; optimal polynomial intersection; OPI; Kravchuk polynomials; Jacobi matrices; finite-size effects; Airy asymptotics; quantum advantage},
}

\begin{abstract}
	\Ac{DQI} is a quantum algorithm for combinatorial optimization based on a duality between optimization and coding theory, whose application to the \ac{OPI} problem suggests an advantage over classical algorithms.
	While its asymptotic performance is described by the so-called semicircle law, its behavior for finite-size instances has received less attention.
	In this work, we investigate this finite-size behavior by deriving explicit analytical bounds on the optimal performance of \ac{DQI}.

	Under suitable decoding assumptions, the optimal expected performance of \ac{DQI} is governed by the largest eigenvalue of a tridiagonal matrix.
	Although this eigenvalue can be computed numerically for any given instance, statements that hold for entire families of instances, such as performance guarantees for all sizes and convergence rates, require analytical bounds.
	Leveraging a connection to Kravchuk polynomials, we derive an analytical upper bound on this eigenvalue and construct an explicit sine-shaped trial vector yielding an elementary lower bound.
	Using an Airy-type expansion, we establish that as the number of constraints $m$ tends to infinity, the normalized largest eigenvalue approaches its semicircle-law limit with a leading correction of order $m^{-2/3}$.
	Our sine lower bound reproduces both this scaling and the parameter dependence of the leading correction, up to a universal constant factor.

	Applying these results to balanced \ac{OPI}, we derive an analytical lower bound on the performance gap between \ac{DQI} and Prange's algorithm.
	For an explicit family of finite instances over prime fields $\FF_p$, we certify an additive gap in the expected fraction of satisfied constraints exceeding $0.1$ for all primes $p \geq 83$ and exceeding $0.15$ for all $p \geq 1009$.
\end{abstract}


\section{Introduction}
Combinatorial optimization is a popular potential application of quantum computers~\cite{abbas2024ChallengesOpportunitiesa}.
However, for its common problems, which are typically NP-hard, the known quantum speed-ups are quadratic or only slightly larger~\cite{Dalzell23QuantumAlgorithmsA},
and a practical quantum advantage is expected to require speed-ups beyond quadratic ones in the foreseeable future~\cite{Babbush20FocusBeyondQuadratic,Hoefler23DisentanglingHypeFrom}.
A notable exception is \acf{DQI}~\cite{jordan2025OptimizationDecoded}, which provides evidence of a superpolynomial speed-up for the \acf{OPI} problem.

In its original presentation by \citet{jordan2025OptimizationDecoded}, \ac{DQI} applies to the problem of linear constraint satisfaction over a finite field, max-LINSAT.
Building on Regev-style reductions~\cite{regev2009LatticesLearning}, \ac{DQI} uses the quantum Fourier transform to reduce the optimization problem to the decoding of a classical linear code.
Given an efficient classical decoder, \ac{DQI} uses a reversible implementation of it and outputs a state whose measurement distribution is biased towards strings that satisfy many of the given constraints.
The algorithm has received widespread attention, as it provides evidence of a superpolynomial quantum advantage over known classical algorithms for the \ac{OPI} problem, a particular class of max-LINSAT problems. 
\citet{jordan2025OptimizationDecoded} identify an \ac{OPI} parameter regime in which \ac{DQI} satisfies, in expectation, a larger fraction of the constraints than Prange's algorithm~\cite{prange1962UseInformation}, the best-performing polynomial-time classical algorithm identified in their analysis.

The performance of \ac{DQI} is given by the expected fraction of constraints satisfied by the measured solution \cite{jordan2025OptimizationDecoded}.
In the limit of asymptotically large problem instances, it is shown that this performance is quantified by a simple closed-form formula, which Jordan et al.\ call the \emph{semicircle law}.
On instances of finite size, no comparably simple closed-form formula for the algorithm's performance is known.
Instead, Jordan et al.\ show that the expected fraction of constraints satisfied by \ac{DQI} is described by a formula involving the quantity $\vec{w}^\T A \vec{w}$, where $A$ is a tridiagonal matrix appearing in their analysis of the problem and $\vec{w}$ is a normalized vector whose entries encode amplitudes implemented during the \ac{DQI} state preparation and which can be freely chosen.
Hence, understanding (or bounding) the principal eigenvalue of the matrix $A$ allows us to characterize the optimal performance of \ac{DQI} on a given, finite problem instance.
Previous work has considered expressions for $\vec{w}$ to obtain performance guarantees~\cite{jordan2025OptimizationDecoded,apte2026CycleCodes}, or to simplify the \ac{DQI} state preparation algorithm~\cite{rosmanis2026NearlyLinearTime}.
However, these choices are not designed to optimize the expected fraction of satisfied constraints at finite problem sizes, motivating the search for accurate analytical bounds on the principal eigenvalue of $A$.

\begin{figure}[htbp]
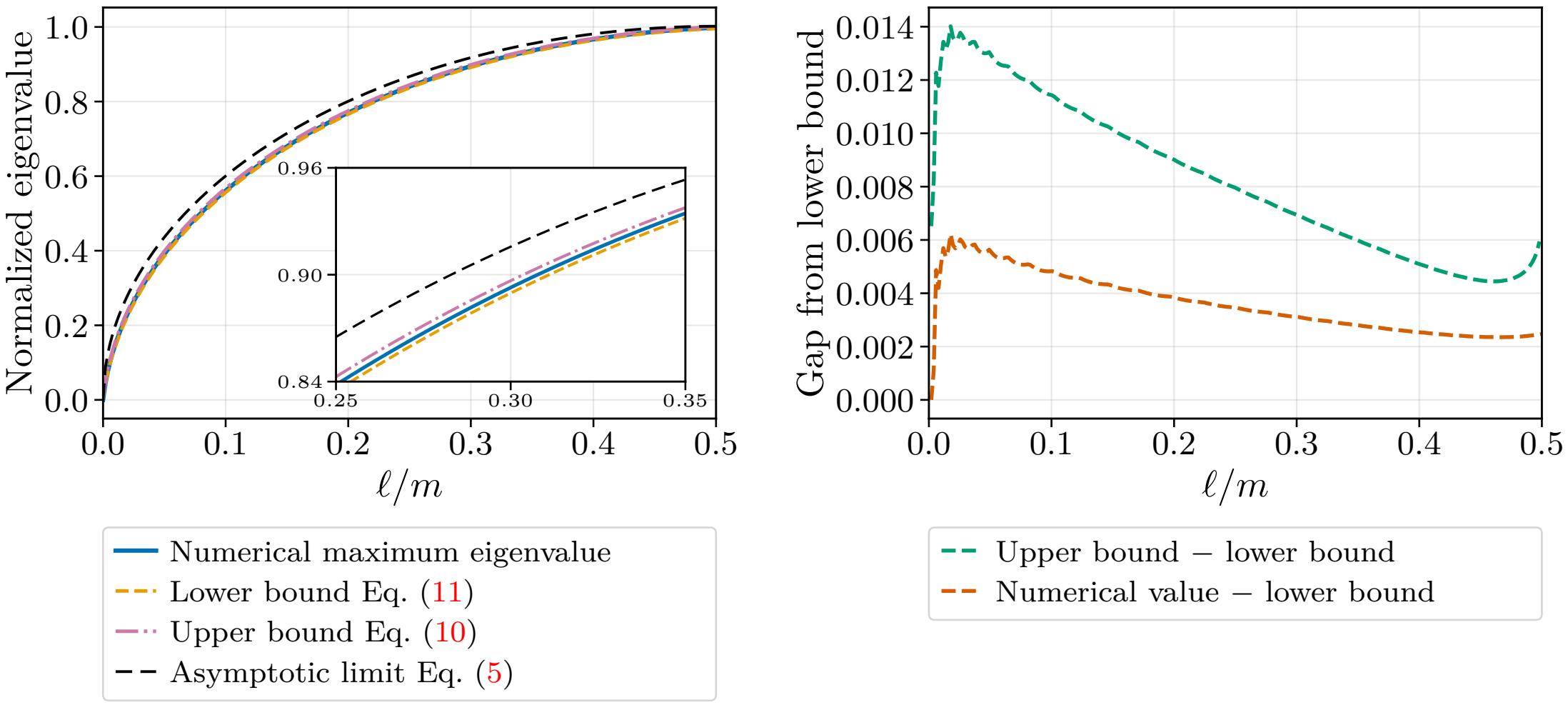

	\centering

	\begin{subfigure}[t]{0.49\textwidth}
		\vspace{0pt}
		\centering
		\resizebox{\linewidth}{!}{%
			\input{fig_1a.pgf}
		}
		\caption{Normalized principal eigenvalue and finite-size bounds.}
		\label{fig:finite_bounds_a}
	\end{subfigure}
	\hfill
	\begin{subfigure}[t]{0.49\textwidth}
		\vspace{0pt}
		\centering
		\resizebox{\linewidth}{!}{%
			\input{fig_1b.pgf}
		}
		\caption{Gaps relative to the sine-vector lower bound.}
		\label{fig:finite_bounds_b}
	\end{subfigure}

	\caption{Comparison of our analytical finite-size bounds with the numerically computed principal eigenvalue of the \ac{DQI} matrix.
		We fix $m = 508$ and $\rho=254/509$, corresponding to balanced \ac{OPI} over $\FF_{509}$, and vary the decoding cutoff $\ell$.
		(a) Comparison of the numerically computed normalized principal eigenvalue with the upper bound obtained from Kravchuk zeros, the sine-vector lower bound, and the asymptotic semicircle-law expression.
		For each $\ell$, the support size $q$ is chosen to maximize the sine lower bound.
		The inset magnifies the region $0.25 \leq \ell/m \leq 0.35$.
		(b) Differences between the sine lower bound and the numerically computed principal eigenvalue and upper bound, respectively.
	}
	\label{fig:finite_bounds}
\end{figure}

In this work, we provide the following results.
\begin{itemize}
	\item We derive explicit upper and lower bounds for the principal eigenvalue of $A$, given in \cref{prop:finite_upper_bound} and \cref{thm:sine_bound}.
	      \Cref{fig:finite_bounds} illustrates their accuracy for a fixed problem size and different choices of the parameter $\ell$ (see \cref{sec:dqi_setup} for an explanation of the \ac{DQI} parameters), comparing them with the numerically computed principal eigenvalue of $A$ and the asymptotic semicircle law.
	\item We characterize the leading finite-size deviation of the principal eigenvalue of $A$ from the semicircle law as the number of constraints $m$ tends to infinity.
	      More precisely, we show in \cref{thm:airy_asymptotics} that the difference between the semicircle law value $\Phi$ and the normalized largest eigenvalue of $A$ is given by
	      \begin{equation*}
		      \Phi-\frac{\lambda_{\max}(A)}{m} = c\cdot G \cdot  m^{-2/3} + O(m^{-1}),
	      \end{equation*}
	      where $c\approx 2.338$ and $G$ is a function of the problem parameters.
	      We show that our lower bound reproduces the scaling and parameter dependence of the leading correction, differing from the above constant $c$ only by a universal factor of roughly $1.09$.
	\item We use our lower bound to find an explicit finite-size performance guarantee for \ac{DQI} applied to the \ac{OPI} problem in a regime proposed by Jordan et al.\ as a challenge to the classical algorithms community.
	      Specifically, we show in \cref{prop:sine_delta_gap} that for the given choice of parameters, the expected fraction of satisfied constraints of \ac{DQI} exceeds that achieved by Prange's algorithm by more than $1/10$.
\end{itemize}

Our mathematical analysis builds on two ingredients.
Our lower bound is obtained by using an explicit normalized trial vector $\vec{w}$ with a sine profile supported on a trailing window of adjustable size and computing $\vec{w}^\T A \vec{w}$ for this choice.
To obtain the upper bound and the finite-size asymptotics of the exact principal eigenvalue, we use a connection between \ac{DQI} and Kravchuk polynomials, also studied by \citet{sun2026WorstCaseOptimal} and \citet{marwaha2026ComplexityDecoded}.
In particular, relating the principal eigenvalue to the largest zero of a Kravchuk polynomial allows us to draw from the body of literature on Kravchuk zeros and their asymptotic properties~\cite{levenshtein1983BoundsPackings,levenshtein1995KrawtchoukPolynomials,levenshtein1998UniversalBounds,krasikov2001NonnegativeQuadratic,krasikov2009ZerosDiscrete,area2012ZerosClassical,area2015BoundsZeros,jooste2014BoundsZeros,ismail1998StrongAsymptotics,li2000UniformAsymptotic,zhu2006AsymptoticExpansions,dai2007GlobalAsymptotics,dominici2008AsymptoticAnalysis,baik2007DiscreteOrthogonal}.
The limit of the largest Kravchuk zero that corresponds to the semicircle law is classical~\cite{mceliece1977NewUpper,kuijlaars1999AsymptoticZero,dragnev2000ProblemPotential}.
In particular, our upper bound is obtained as a direct application of a bound from Krasikov and Zarkh~\cite{krasikov2009ZerosDiscrete}, and our finite-size asymptotic analysis of the exact eigenvalue heavily relies on results from~\cite{li2000UniformAsymptotic}.
While our lower bound immediately implies a lower bound on the largest zero of Kravchuk polynomials, this particular bound does not, to the best of our knowledge, appear in the literature on that subject.
Concretely, we are not aware of a result which provides an explicit closed-form (in particular, not involving zeros of other orthogonal polynomials) lower bound matching the finite-size performance of our sine bound and capturing the leading $m^{-2/3}$ correction.
We include a more detailed comparison with literature results in \cref{sec:comparison_bounds}.

Since the introduction of \ac{DQI}, several works have analyzed its limitations and extensions.
These include complexity-theoretic analyses and classical comparisons~\cite{marwaha2026ComplexityDecoded,kramer2026TightInapproximability,kramer2026ApproximabilityLimits,kramer2026ProvableQuantum,sun2026WorstCaseOptimal,parekh2025quantumadvantagedecodedquantum,anschuetz2026SpinGlass,horinaga2026WorstCaseQuantum,gil-fuster2026ApproximateSampling}, algorithmic improvements and related quantum decoding techniques~\cite{khattar2025VerifiableQuantum,patamawisut2025QuantumCircuit,chailloux2025QuantumAdvantage,chailloux2025OPISoft,blanvillain2026QuantumDecoding,rosmanis2026NearlyLinearTime} and extensions to other classes of classical and quantum problems~\cite{gu2025algebraicgeometrycodesdecoded,bu2026multivariatedecodedquantuminterferometry,schmidhuber2025HamiltonianDecoded,bu2026HamiltonianDecoded,krajenbrink2026DecodedQuantum,shang2026QuantumGibbs,shang2026SimpleSources,matthews2026COFIDQICurvebased,apte2026CycleCodes}.
Our work complements this existing literature in two ways.
First, we characterize the convergence of the optimal performance of \ac{DQI} to the asymptotic semicircle law by showing that the leading-order finite-size deviation is of order $\Theta(m^{-2/3})$.
This quantifies the convergence observed numerically by Jordan et al.~\cite{jordan2025OptimizationDecoded} and allows us to sharpen the finite-size estimate derived in~\cite[Eq.~(44)]{apte2026CycleCodes} for sufficiently large instances in the regime where our results apply.
Second, our explicit bounds allow quantities depending on the principal eigenvalue of the \ac{DQI} matrix $A$ to be bounded analytically at finite sizes.
For example, the treatment of \citet{bu2026DecodedQuantum} shows that the performance of \ac{DQI} under depolarizing noise is described by a formula involving this eigenvalue, for which our bounds yield finite-size guarantees.
Another example is the work of \citet{mazumder2026discoveringnewproblemsdecoded}, in whose context our results can be used to provide analytical bounds for performance gaps entering comparisons between \ac{DQI} and classical algorithms such as repeated uses of Prange's algorithm.

The rest of this paper is structured as follows. In~\cref{sec:dqi_setup}, we recall the DQI framework and its performance characterization in terms of the largest eigenvalue of the DQI matrix. In~\cref{sec:spectral_analysis}, we relate this matrix to Kravchuk polynomials, derive explicit finite-size upper and lower bounds, and analyze their asymptotic accuracy. In~\cref{sec:opi_advantage}, we apply the sine-vector lower bound to balanced \ac{OPI} and obtain analytical certificates of advantage over Prange's algorithm for finite instances. The appendices provide the uniform asymptotic estimates used in the spectral analysis and comparisons of our sine-vector bound with Kravchuk bounds found in the literature.

\section{DQI setup and notation}\label{sec:dqi_setup}
We briefly recall the \ac{DQI} framework and introduce the relevant notation for this work, which is summarized later in \cref{tab:dqi_notation}.
\Ac{DQI} is a quantum optimization algorithm targeting the max-LINSAT problem over a finite field $\FF_p$, which is defined as follows.

\begin{problem}[max-LINSAT]\label[problem]{prob:max_linsat}\leavevmode
\begin{description}[font=\normalfont\itshape, labelwidth=\widthof{\itshape Output:}, leftmargin=!, labelsep=0.8em, nosep, topsep=0.3\baselineskip]
	\item[Input:] A prime $p$, a matrix $B \in \FF_p^{m \times n}$ and subsets $F_1, \dots, F_m \subset \FF_p$.
	\item[Output:] An assignment $\vec{x} \in \FF_p^n$ maximizing the number of satisfied constraints
	      \begin{equation*}
		      s(\vec{x}) \coloneqq \abs{\Set{i \in \Set{1, \dots, m} : (B\vec{x})_i \in F_i}}.
	      \end{equation*}
\end{description}
\end{problem}

We consider the case where $1 \leq\abs{F_i} = r < p$ for all $i\in [m]\coloneqq \Set*{1,2, \dots, m}$.
Given an instance of max-LINSAT, we take $f(\vec{x}) = 2s(\vec{x}) - m$ as its objective function.
For a suitably normalized polynomial $P$ of degree at most $\ell$, \ac{DQI} provides, under decoding assumptions on the value of $\ell$, an efficient method to prepare the quantum state~\cite[Supplementary information, Eq.~(2), p.~2]{jordan2025OptimizationDecoded}
\begin{equation}\label{eq:dqi_state_ket}
	\ket{P(f)} = \sum_{\vec{x}\in\FF_p^n} P(f(\vec{x}))\ket{\vec{x}}.
\end{equation}
Choosing the coefficients of $P$ appropriately allows us to bias a computational basis measurement of $\ket{P(f)}$ towards strings $\vec{x}$ with a high objective value.

One step of the state preparation algorithm requires coherently decoding error patterns of weight up to $\ell$ on the classical linear code
\begin{equation}\label{eq:def:Cperp}
	C^\perp \coloneqq \{\vec{y}\in\FF_p^m:B^\T \vec{y}=\vec{0}\}.
\end{equation}
The error-correcting capabilities of efficient decoders for $C^\perp$ hence limit the choice of $\ell$, which cannot be chosen arbitrarily large.

The performance of the \ac{DQI} algorithm is measured by the expected fraction of constraints satisfied by the measurement outcome $\vec{x}$, where the expectation value is taken over the outcome distribution of a computational basis measurement of $\ket{P(f)}$.
The goal is therefore to choose $P$ such that it maximizes this expectation.
\Citet{jordan2025OptimizationDecoded} show that this expectation is governed by the following matrix.
Consider an integer $0 \leq \ell < m$ and denote $\rho \coloneqq \tfrac{r}{p}$, $a_k \coloneqq \sqrt{k(m-k+1)}$ and $d_\rho \coloneqq \tfrac{1 - 2 \rho}{\sqrt{\rho(1-\rho)}}$.
Then the DQI matrix is the following symmetric tridiagonal matrix:
\begin{equation} \label{eq:DQI_matrix}
	A^{(m, \ell, d_\rho)} = \begin{pmatrix}
		0   & a_1    &         &        &             \\
		a_1 & d_\rho & a_2     &        &             \\
		    & a_2    & 2d_\rho & \ddots &             \\
		    &        & \ddots  &        & a_\ell      \\
		    &        &         & a_\ell & \ell d_\rho
	\end{pmatrix}
	\in \RR^{(\ell +1) \times (\ell +1)}.
\end{equation}
Under the assumption that the code distance is large enough, i.e., the linear code \eqref{eq:def:Cperp} has minimum distance $d^\perp>2\ell+1$, the expected number of satisfied constraints equals $m \rho + \sqrt{\rho(1 - \rho)}\, \vec{w}^\T A \vec{w}$, where $\vec{w} = (w_0, \dots, w_\ell)^\T$ is a normalized vector whose entries determine the coefficients of the polynomial $P$~\cite[Supplementary information, Lemma~6.2, p.~18]{jordan2025OptimizationDecoded}.
Maximizing over $\vec{w}$ selects a principal eigenvector, so that the optimal expected number of satisfied constraints is given by
\begin{equation} \label{eq:dqi_performance}
	\langle s^{(m, \ell, \rho)} \rangle_{\DQI} = m\rho + \sqrt{\rho(1-\rho)}\lambda_{\max}^{(m, \ell, \rho)},
\end{equation}
where $\lambda_{\max}^{(m, \ell, \rho)}$ denotes the largest eigenvalue of the matrix $A^{(m, \ell, d_\rho)}$.

We use the normalized quantities $\bar{\lambda}^{(m, \ell, \rho)}_{\max} \coloneqq \lambda_{\max}^{(m, \ell, \rho)}/m$ and $\bar{s}^{(m, \ell, \rho)}_{\DQI} \coloneqq \langle s^{(m, \ell, \rho)} \rangle_{\DQI}/m$ and, when the parameters $m$, $\ell$ and $\rho$ are clear from the context, omit the superscripts.
Moreover, for fixed $\rho \in (0,1)$ and $0 < \mu \leq \min\Set{1/2, 1-\rho}$, we recall the following asymptotic result from~\cite[Supplementary information, Lemma~6.3, p.~23]{jordan2025OptimizationDecoded}:

\begin{equation} \label{eq:semicircle}
	\lim_{\substack{m, \ell \to \infty \\ \ell/m \to \mu}} \bar{\lambda}^{(m, \ell, \rho)}_{\max} = d_\rho \mu + 2 \sqrt{\mu(1 - \mu)} \eqqcolon \Phi_\rho(\mu).
\end{equation}

\begin{table}[htbp]
	\centering
	\small
	\renewcommand{\arraystretch}{1.15}
	\begin{tabular}{@{}p{0.24\linewidth}p{0.70\linewidth}@{}}
		\hline
		\textbf{Symbol}                            & \textbf{Meaning}                                                                                                         \\
		\hline
		$p$                                        & Size of the finite field $\FF_p$, where $p$ is a prime.                                                                  \\
		$m,\ n$                                    & Number of constraints and number of variables, respectively.                                                             \\
		$B,\ \vec{x}$                              & Constraint matrix $B\in\FF_p^{m\times n}$ and candidate
		assignment $\vec{x}\in\FF_p^n$.                                                                                                                                       \\
		$F_i,\ r,\ \rho$                           & Set of accepted values for constraint $i$, common
		set size $r=\abs{F_i}$, and accepted fraction $\rho=r/p$, with
		$0<\rho<1$.                                                                                                                                                           \\
		$s(\vec{x})$                               & Number of constraints satisfied by $\vec{x}$.                                                                            \\
		$C^\perp,\ d^\perp$                        & Linear code $C^\perp \coloneqq \{\vec{y}\in\FF_p^m:B^\T \vec{y}=\vec{0}\}$
		used in the decoding step, and its minimum distance.                                                                                                                  \\
		$\ell$                                     & Decoding cutoff.
		\\
		$P$                                        & Polynomial of degree at most $\ell$ that determines the
		output amplitudes.
		\\
		$\vec{w}=(w_0,\ldots,w_\ell)^\top$         & Normalized vector of amplitudes associated with the \ac{DQI} state.
		\\
		$f(\vec{x})$                               & Objective function $f(\vec{x}) = 2s(\vec{x}) - m$, the number of satisfied minus the number of unsatisfied constraints.
		\\
		$A^{(m,\ell,d_\rho)}$                      & \ac{DQI} matrix, \cref{eq:DQI_matrix}.
		\\
		$a_k,\ d_\rho$                             & Entries $a_k = \sqrt{k(m-k+1)}$ and $d_\rho = (1-2\rho)/\sqrt{\rho(1-\rho)}$ of the \ac{DQI} matrix.                     \\
		$\lambda_{\max}^{(m,\ell,\rho)}$           & Largest eigenvalue of $A^{(m,\ell,d_\rho)}$.
		\\
		$\langle s^{(m,\ell,\rho)} \rangle_{\DQI}$ & Optimal expected number of constraints satisfied by \ac{DQI}, \cref{eq:dqi_performance}.
		\\
		$\bar{\,\cdot\,}$                          & Normalization by $m$, e.g., $\bar{\lambda}_{\max} = \lambda_{\max}/m$ and $\bar{s}_{\DQI} = \langle s \rangle_{\DQI}/m$.
		\\
		$\mu,\ \Phi_\rho(\mu)$                     & Limiting ratio $\ell/m$ and semicircle law $\Phi_\rho(\mu) = d_\rho\mu + 2\sqrt{\mu(1-\mu)}$, \cref{eq:semicircle}.
		\\
		\hline
	\end{tabular}
	\caption[Notation introduced in \cref{sec:dqi_setup}.]{Notation introduced in \cref{sec:dqi_setup}.
		\label{tab:dqi_notation}}
\end{table}

\section{Spectral analysis of the DQI matrix}\label{sec:spectral_analysis}
While~\cref{eq:semicircle} characterizes the asymptotic behavior of the normalized principal eigenvalue of $A^{(m, \ell, d_\rho)}$, the aim of this section is to analyze $\lambda_{\max}^{(m, \ell, \rho)}$ at finite instance sizes $m$.
We first relate the \ac{DQI} matrix to the Jacobi matrix of Kravchuk polynomials.
This allows us to obtain an explicit upper bound on the eigenvalue $\lambda_{\max}^{(m, \ell, \rho)}$ and to determine the leading finite-size correction to~\cref{eq:semicircle} from the asymptotic theory of the extreme Kravchuk zeros.
In addition, we construct an explicit lower bound using a localized trial vector and show that it captures the correct leading-order finite-size scaling.

\subsection{Kravchuk representation}
Real symmetric tridiagonal matrices with positive off-diagonal entries are called \emph{Jacobi matrices}.
They correspond one-to-one to families of orthonormal polynomials: their entries are the coefficients of the polynomials' three-term recurrence relation, and the eigenvalues of the $k \times k$ Jacobi matrix are the zeros of the degree-$k$ polynomial~\cite[\S 18.2(vi)]{NIST:DLMF}.
We use this to relate the \ac{DQI} matrix $A^{(m,\ell,d_\rho)}$ to Kravchuk polynomials.

For $N \in \NN$, and $p_K \in (0, 1)$, let $\Set{\mathcal{K}_k(x;N, p_K)}_{k=0}^N$ denote the Kravchuk polynomials in the normalization satisfying the three-term recurrence relation
\begin{equation} \label{eq:Kravchuk_recurrence}
	x \krav_k (x;N,p_K) = u_{k+1} \krav_{k+1} (x;N,p_K) + v_k \krav_k (x;N,p_K) + u_k \krav_{k-1} (x;N,p_K), \quad 0 \leq k < N, 
\end{equation}
where $u_k = \sqrt{kp_K (1-p_K)(N-k+1)}$, $v_k = p_K(N-k)+k(1-p_K)$ and $\krav_{-1} = 0$, $\krav_0 = 1$~\cite[Eq.~(18.22.2), Table~18.22.1 and Eq.~(18.2.11\_8)]{NIST:DLMF}.
As recalled above, the eigenvalues of the Jacobi matrix with diagonal entries $v_0, \dots, v_k$ and off-diagonal entries $u_1, \dots, u_k$ are the zeros of $\krav_{k+1}(x; N, p_K)$.

For $1 \leq k \leq m$, denote the largest zero of the degree-$k$ Kravchuk polynomial $\krav_{k}(x; m, \rho)$ by $x_{\max}^{(m, k, \rho)}$.
This maximum zero is related to the \ac{DQI} matrix by the following relation, which is established by \citet[Proposition~3.2]{sun2026WorstCaseOptimal}.

\begin{lemma} \label[lemma]{lemma:dqi_kravchuk_relation}
	Let $0 \leq \ell < m$ and consider the largest zero of the Kravchuk polynomial $\krav_{\ell+1}(x; m, \rho)$, denoted by $x_{\max}^{(m, \ell + 1, \rho)}$.
	Then
	\begin{equation} \label{eq:dqi_kravchuk_relation}
		\lambda_{\max}^{(m, \ell, \rho)} = \frac{x_{\max}^{(m, \ell+1, \rho)} - m \rho}{\sqrt{\rho(1 - \rho)}}.
	\end{equation}
\end{lemma}

\begin{proof}
	Define $J = m \rho \1 + \sqrt{\rho(1-\rho)}A^{(m, \ell, d_\rho)}$.
	Then, $J_{k, k} = v_k$ and $J_{k, k+1} = u_{k+1}$ are the recurrence coefficients associated with the Kravchuk parameters $N = m$ and $p_K = \rho$.
	Therefore, $J$ is the $(\ell+1) \times (\ell+1)$ Jacobi matrix associated with $\krav_{\ell +1}(x; m, \rho)$.
	Hence, the eigenvalues of $J$ are the zeros of $\krav_{\ell+1}(x; m, \rho)$.
	As $J$ is obtained by rescaling $A^{(m, \ell, d_\rho)}$ by a positive factor and shifting it, the claim follows.
\end{proof}

Hence, bounds and asymptotic results for the largest zeros of Kravchuk polynomials translate directly into corresponding statements for the principal eigenvalue of the \ac{DQI} matrix.

\begin{remark}[Origin of the Kravchuk polynomials] \label[remark]{rem:binomial_origin}
	The appearance of Kravchuk polynomials can be understood from the probabilistic structure of max-LINSAT; related connections are discussed in~\cite{sun2026WorstCaseOptimal,marwaha2026ComplexityDecoded}.
	For uniformly random $\vec{x} \in \FF_p^n$, the vector $B\vec{x}$ is uniformly distributed on the code spanned by the columns of $B$, whose dual code is $C^\perp$.
	Hence, any $d^\perp - 1$ of its coordinates are independent and uniformly distributed on $\FF_p$~\cite{macwilliams1977TheoryErrorCorrecting}, so that the random variables $b_i$, defined by $b_i \coloneqq 1$ if $(B\vec{x})_i \in F_i$ and $b_i \coloneqq 0$ otherwise, are $(d^\perp-1)$-wise independent Bernoulli random variables with parameter $\rho$.
	With $s(\vec{x}) = \sum_{i=1}^m b_i$, the objective function is given by $f(\vec{x}) = 2s(\vec{x})  - m$.
	Hence, the amplitude $P(f) = P(2s - m)$ is a polynomial of degree at most $\ell$ in $s$.
	Measuring the state~\eqref{eq:dqi_state_ket} yields
	\begin{equation}
		\langle s \rangle_{\DQI} = \frac{\mathbb{E}_{\vec{x}}[s(\vec{x})\, P(f(\vec{x}))^2]}{\mathbb{E}_{\vec{x}}[P(f(\vec{x}))^2]},
	\end{equation}
	where the expectation is taken over uniformly random $\vec{x}$.
	As $P(f)^2$ has degree at most $2\ell$ in $s$, the numerator and denominator of $\langle s \rangle_{\DQI}$ only involve moments of $s$ up to order $2\ell+1$.
	Since the $k$-th moment of $s$ only involves products of at most $k$ distinct Bernoulli random variables $b_i$, these moments coincide with those of the binomial distribution $\mathrm{Bin}(m, \rho)$ for $d^\perp > 2 \ell +1$.
	The Kravchuk polynomials $\krav_k(s; m, \rho)$ are the orthonormal polynomials associated with this binomial distribution~\cite[Table~18.19.1]{NIST:DLMF}.
	Expanding $p^{n/2}P(2s-m) = \sum_{k=0}^{\ell} w_k \krav_k(s; m, \rho)$ therefore gives $\mathbb{E}[P(f)^2] = p^{-n}\norm{\vec{w}}^2$ and, by the recurrence relation~\eqref{eq:Kravchuk_recurrence}, $\mathbb{E}[s\, P(f)^2] = p^{-n}\vec{w}^\T J \vec{w}$ with $J$ as in the proof of \cref{lemma:dqi_kravchuk_relation}.
	This recovers the expression $\langle s \rangle_{\DQI} = m\rho + \sqrt{\rho(1-\rho)}\, \vec{w}^\T A^{(m,\ell,d_\rho)} \vec{w}$ for normalized $\vec{w}$ from~\cite[Supplementary information, Lemma~6.2, p.~18]{jordan2025OptimizationDecoded} and explains the role of the distance condition $d^\perp > 2\ell+1$.
\end{remark}

\subsection{Finite-size bounds} \label{sec:finite_bounds}
We first use this correspondence to obtain a finite-size upper bound for $\lambda_{\max}^{(m, \ell, \rho)}$.

\begin{proposition}[Finite-size upper bound] \label[proposition]{prop:finite_upper_bound}
	Let $2\leq \ell +1 < (1 - \rho)m$ and denote
	\begin{equation}
		X^+ \coloneqq \bigg(\sqrt{\rho(m - (\ell +1))} + \sqrt{(1 - \rho)(\ell +1)}\bigg)^2.
	\end{equation}
	Then the largest eigenvalue of the DQI matrix \eqref{eq:DQI_matrix} is bounded as
	\begin{equation}\label{eq:lambda_kz}
		\lambda_{\max}^{(m, \ell, \rho)} < \frac{1}{\sqrt{\rho(1 - \rho)}} \Bigg[X^+ - \Bigg(\frac{3^3\sqrt{\rho(1 - \rho)}(m - X^+)X^+}{2^2 \sqrt{(\ell +1)(m - (\ell +1))}}\Bigg)^{\frac{1}{3}} - m \rho \Bigg] \eqqcolon \lambda_{\rm KZ}^{(m, \ell, \rho)}.
	\end{equation}
\end{proposition}

\begin{proof}
	This is the upper bound on the largest Kravchuk zero of \citet[Theorem~6, Eq.~(15)]{krasikov2009ZerosDiscrete}, hence the subscript KZ.
	Their polynomials $K_k^n(x; q)$ are orthogonal with respect to the binomial weight with parameter $q$, so with $n = m$, $k = \ell + 1$ and $q = \rho$ they have the same zeros as $\krav_{\ell+1}(x; m, \rho)$, and their turning point $\mu_2$ equals $X^+$.
	Their assumptions $k \geq 2$ and $k < (1 - q)n$ give the stated range of $\ell$.
	Applying \cref{lemma:dqi_kravchuk_relation} to translate the bound on $x_{\max}^{(m, \ell+1, \rho)}$ into a bound on $\lambda_{\max}^{(m, \ell, \rho)}$ yields \cref{eq:lambda_kz}.
\end{proof}

We obtain a corresponding lower bound by computing the Rayleigh quotient $\vec{w}^\T A^{(m, \ell, d_\rho)} \vec{w}$ for an explicit trial vector $\vec{w}$.
The constant-coefficient analogue of the \ac{DQI} matrix is a tridiagonal Toeplitz matrix, whose principal eigenvector has a sine profile.
Motivated by this, we introduce a support size $q \in \Set{2, \dots, \ell+1}$ and choose $\vec{w}$ to have a sine profile on the $q$ coordinates $k = \ell -q +1, \dots, \ell$.

\begin{theorem}[Sine-vector lower bound] \label[theorem]{thm:sine_bound}
	Let $q \in \ZZ$ with $2 \leq q \leq \ell +1$  and define $\theta_q \coloneqq \tfrac{\pi}{q +1}$.
	Then the largest eigenvalue of the DQI matrix \eqref{eq:DQI_matrix} is bounded as
	\begin{equation}
		\label{eq:sine_bound}
		\begin{aligned}
			\lambda_{\max}^{(m, \ell, \rho)} & \geq d_\rho\bigg(\ell -\frac{q-1}{2}\bigg) + \cos(\theta_q)\bigg(\sqrt{(\ell-q+2)(m - \ell +q - 1)} + \sqrt{\ell(m - \ell +1)}\bigg) \\
			                                 & \eqqcolon \lambda_{\rm sin}^{(m, \ell, \rho)}(q).
		\end{aligned}
	\end{equation}
\end{theorem}

\begin{proof}
	Set $k_0 = \ell - q + 1$ and define the normalized vector $\vec{w} \in \RR^{\ell +1}$ by
	\begin{equation}\label{eq:sine_vector}
		w_{k_0+j} \coloneqq
		\begin{cases}
			\sqrt{\frac{2}{q+1}} \sin \frac{(j+1)\pi}{q+1}, \quad & j = 0, \dots, q-1 \\
			0,                                                    & \text{else}.
		\end{cases}
	\end{equation}
	Further, set $a(x) \coloneqq \sqrt{x(m-x + 1)}$, $0 \leq x \leq \ell$.
	Computing the Rayleigh quotient $\vec{w}^\T A^{(m, \ell, d_\rho)} \vec{w}$ yields
	\begin{equation} \label{eq:exact_rayleigh}
		\lambda_{\max}^{(m, \ell, \rho)} \geq d_\rho\bigg(\ell -\frac{q-1}{2}\bigg) +  \frac{4}{(q+1)} \sum_{j= 1}^{q-1}a(k_0+j)\sin[(j+1)\theta_q]\sin[j \theta_q].
	\end{equation}
	For brevity, write $s_j \coloneqq \sin[j\theta_q]$ for $0 \leq j \leq q+1$ so that $s_0 = s_{q+1} = 0$.
	Trigonometric identities then yield $s_{j-1} + s_{j+1} = 2 \cos(\theta_q)s_j$.
	Now,
	\begin{equation} \label{eq:sine_identity}
		2 \sum_{j= 1}^{q-1}s_j s_{j+1} = \sum_{j = 1}^{q} s_j(s_{j-1} + s_{j+1}) = 2 \cos(\theta_q) \sum_{j = 1}^{q} s_j^2 = (q+1)\cos \theta_q,
	\end{equation}
	where we used $\sum_{j=1}^q s_j^2 = (q+1)/2$.

	Using the symmetry $s_j = s_{q + 1 -j}$, we bound the sum in the Rayleigh quotient as
	\begin{equation}
		\begin{aligned}
			2 \sum_{j= 1}^{q-1}a(k_0+j)s_{j+1}s_j
			 & = \sum_{j= 1}^{q-1}(a(k_0+j) + a(\ell + 1 - j))s_{j+1}s_j          \\
			 & \geq \big(a(k_0+1) + a(\ell)\big) \sum_{j= 1}^{q-1}s_{j+1}s_j      \\
			 & = \big(a(k_0+1) + a(\ell)\big) \frac{q+1}{2} \cos \frac{\pi}{q+1},
		\end{aligned}
	\end{equation}
	where the inequality follows from the concavity of the function $a$ and the last equality follows from \cref{eq:sine_identity} above.
	Inserting this bound into \cref{eq:exact_rayleigh} yields the claim.
\end{proof}

The lower bound from~\cref{thm:sine_bound} still depends on the choice of the support size $q$.
For fixed $m, \ell, \rho$, we choose $q_{\rm{best}} \in \argmax_{2 \leq q \leq \ell + 1}\lambda_{\sin}^{(m, \ell, \rho)}(q)$, which yields the strongest bound of this form.

For comparison with the asymptotic value \eqref{eq:semicircle}, we denote the normalized bounds by
\begin{equation}
	\bar{\lambda}_{\sin}^{(m, \ell, \rho)}(q) \coloneqq \frac{\lambda_{\sin}^{(m, \ell, \rho)}(q)}{m}, \quad \bar{\lambda}_{\rm KZ}^{(m, \ell, \rho)} \coloneqq \frac{\lambda_{\rm KZ}^{(m, \ell, \rho)}}{m}.
\end{equation}

\Cref{fig:finite_bounds} illustrates the accuracy of our finite-size bounds for $m = 508$ and $\rho \approx 1/2$, using the optimal support size $q$ for each $\ell$.
Both bounds closely bracket the numerically computed principal eigenvalue over the parameter range shown.
\Cref{fig:finite_bounds_b} displays the remaining differences on a finer scale.

While this comparison shows the quality of the finite-size bounds for a fixed problem size, it does not address how the bounds behave with increasing instance size $m$.
In the following subsection, we investigate this question by determining the leading finite-size correction to the asymptotic value $\Phi_\rho$ and comparing it with the corrections obtained from the explicit upper and lower bounds.

\subsection{Finite-size asymptotics}
The semicircle law \eqref{eq:semicircle} determines the leading behavior of $\bar{\lambda}_{\max}^{(m, \ell, \rho)}$ as $m \to \infty$ while $\ell/m \to \mu$.
In this subsection we investigate the leading finite-size deviations from the asymptotic value $\Phi_\rho(\ell/m)$ of the normalized principal eigenvalue of $A^{(m, \ell, d_\rho)}$ and the explicit bounds derived above.

We consider the regime where $\rho \in (0, 1)$ and $\varepsilon > 0$ are fixed and let $\left(\ell_m \right)_{m \in \NN}$ be a sequence of integers such that
\begin{equation} \label{eq:bounding_mu_m}
	\varepsilon \leq \mu_m \coloneqq \frac{\ell_m}{m}  \leq 1- \rho - \varepsilon
\end{equation}
for all sufficiently large $m$.
Keeping $\mu_m$ bounded away from the endpoints $0$ and $1- \rho$ allows us to obtain remainder estimates in the asymptotic expansions below that are uniform in $\mu_m$.
More precisely, the constants implicit in the $O(\argdot)$ notation may depend on $\varepsilon$ and $\rho$, but not on $\mu_m$.

Throughout this subsection, we use the quantities
\begin{equation}
	\alpha(x) \coloneqq \sqrt{x (1 - x)}, \quad \gamma_\rho(\mu) \coloneqq d_\rho  + \frac{1 - 2 \mu}{\alpha(\mu)} \quad \text {and} \quad G(\rho, \mu) \coloneqq \alpha(\mu)^{1/3}\gamma_\rho(\mu)^{2/3}.
\end{equation}
Note that $\gamma_\rho(\mu) = \Phi^\prime_\rho(\mu)$ is positive and bounded away from zero in the regime considered.

We first determine the asymptotic expansion of the exact normalized principal eigenvalue $\bar{\lambda}^{(m, \ell_m, \rho)}_{\max}$ of the \ac{DQI} matrix \eqref{eq:DQI_matrix}.

\begin{theorem}[Finite-size asymptotics of the principal eigenvalue] \label[theorem]{thm:airy_asymptotics}
	Let $\rho \in (0, 1)$, $\varepsilon > 0$ and $(\ell_m)_{m \in \NN}$ be a sequence of integers such that
	\begin{equation}
		\varepsilon \leq \mu_m \coloneqq \frac{\ell_m}{m}  \leq 1- \rho - \varepsilon
	\end{equation}
	for all sufficiently large $m$.
	Then
	\begin{equation}
		\Phi_\rho(\mu_m) - \bar{\lambda}^{(m, \ell_m, \rho)}_{\max} =  \abs{a_1}G(\rho, \mu_m) m^{-2/3}+ O(m^{-1}),
	\end{equation}
	where $a_1 \approx -2.33811$ is the largest real zero of the Airy function (not to be confused with the entry $a_1$ of the \ac{DQI} matrix).
\end{theorem}

This result accomplishes two tasks.
First, it characterizes the convergence of the optimal performance of \ac{DQI} towards its limiting expression \eqref{eq:semicircle}, which was observed numerically by \citet{jordan2025OptimizationDecoded}.
Second, it serves as a benchmark for the sine lower bound derived in the previous subsection by allowing us to determine how well it captures this asymptotic behavior.
Expanding the sine lower bound in the regime where $q_m \to \infty$ with $q_m = o(m)$, we obtain
\begin{equation} \label{eq:Lambda_sin_expansion}
	\Phi_\rho(\mu_m) -\bar{\lambda}_{\sin}^{(m, \ell_m, \rho)}(q_m) = \frac{\gamma_\rho(\mu_m)}{2} \frac{q_m}{m} + \frac{\pi^2 \alpha(\mu_m)}{q_m^2} + O \left ( \frac{q_m^2}{m^2} + \frac{1}{m} + \frac{1}{q_m^3}\right ).
\end{equation}
The two leading correction terms admit an intuitive interpretation in terms of competing effects of the support size $q_m$.
Increasing $q_m$ extends the trial vector further towards smaller indices, where the variation of the matrix coefficients leads to a larger loss.
On the other hand, restricting the trial vector to a finite window introduces a boundary penalty due to the vanishing entries outside of its support.
Increasing $q_m$ allows the entries to vary more gradually, reducing the corresponding loss.
Optimizing this leading-order correction yields the following result.

\begin{theorem}[Asymptotically optimized sine bound] \label[theorem]{thm:asymptotic_optimal_sine}
	Let $\rho$, $\varepsilon$ and $\mu_m$ be as in \cref{thm:airy_asymptotics}.
	Choose
	\begin{equation}
		q_m = \operatorname{round}\left[\left(\frac{4 \pi^2 \alpha(\mu_m)}{\gamma_\rho(\mu_m)}m\right)^{1/3}\right].
	\end{equation}
	Then, as $m \to \infty$,
	\begin{equation}
		\Phi_\rho(\mu_m) - \bar{\lambda}_{\sin}^{(m, \ell_m, \rho)}(q_m) =  C_{\sin} G(\rho, \mu_m)m^{-2/3} + O(m^{-1}),
	\end{equation}
	where $C_{\sin} = \tfrac{3 \pi^{2/3}}{2^{4/3}}$.
\end{theorem}

We obtain
\begin{equation}
	\bar{\lambda}^{(m, \ell_m, \rho)}_{\max} - \bar{\lambda}_{\sin}^{(m, \ell_m, \rho)}(q_m) = \left(C_{\sin} - \abs{a_1}\right)G(\rho, \mu_m)m^{-2/3} + O(m^{-1}).
\end{equation}
Thus, the sine lower bound reproduces the correct scaling and parameter dependence of the leading finite-size correction.
Its coefficient $C_{\sin} \approx 2.554$ exceeds the corresponding coefficient $\abs{a_1} \approx 2.338$ of the principal eigenvalue by about $9.2\%$.

\begin{remark}
	For comparison, a straightforward expansion of the upper bound from~\cref{prop:finite_upper_bound} yields
	\begin{equation}
		\Phi_\rho(\mu_m) - \bar{\lambda}_{\rm KZ}^{(m, \ell_m, \rho)} = C_{\rm KZ} G(\rho, \mu_m)m^{-2/3} + O(m^{-1}), \quad C_{\rm KZ} = \frac{3}{2^{2/3}} \approx 1.89.
	\end{equation}
	Hence, both bounds capture the correct leading scaling and parameter dependence, and we observe that the leading gap between the sine bound and the principal eigenvalue is smaller than that between the KZ bound and the principal eigenvalue.
\end{remark}

\begin{remark}
	It is instructive to compare with trial vectors used elsewhere in the literature.
	\citet{jordan2025OptimizationDecoded} use a vector with constant nonzero entries on the last $q = \lceil \sqrt{\ell} \rceil$ indices.
	For such a vector, the loss due to the finite support is of order $q^{-1}$, instead of the order $q^{-2}$ we obtain for the sine profile.
	The resulting Rayleigh quotient therefore deviates from the asymptotic value $\Phi_\rho(\mu_m)$ by an amount of order $m^{-1/2}$, compared to the $m^{-2/3}$ of our choice.
	\citet{apte2026CycleCodes} and \citet{rosmanis2026NearlyLinearTime} use binomial amplitudes.
	The resulting Rayleigh quotients deviate from $\Phi_\rho(\mu_m)$ by $O(m^{-1/2})$ and $O(m^{-1/2 + c})$, respectively, where $0 < c < 1/2$ is a parameter of the construction.
	While these trial vectors were not optimized to obtain sharp finite-size estimates, this comparison illustrates the effect of the trial-vector profile on the rate of convergence.
\end{remark}

We finish the subsection with the proofs of \cref{thm:airy_asymptotics,thm:asymptotic_optimal_sine}.

\begin{proof}[Proof of \cref{thm:asymptotic_optimal_sine}]
	The expansion in \cref{eq:Lambda_sin_expansion} follows by expanding the square root terms of \cref{eq:sine_bound} in $q_m/m$ and the cosine in $1/q_m$.

	Minimizing the leading-order correction $E_m(q) \coloneqq \tfrac{\gamma_\rho(\mu_m)}{2} \frac{q}{m} + \tfrac{\pi^2 \alpha(\mu_m)}{q^2}$ over $q > 0$ yields the unique minimizer
	\begin{equation} \label{eq:q_cont}
		q_{\mathrm{cont}, m} \coloneqq \Big(\tfrac{4 \pi^2 \alpha(\mu_m)}{\gamma_\rho(\mu_m)}m\Big)^{1/3}.
	\end{equation}

	Choose $q_m = \mathrm{round}(q_{\mathrm{cont}, m})$.
	Since $\alpha(\mu_m)$ and $\gamma_\rho(\mu_m)$ are bounded above and away from zero, we have $q_m = \Theta(m^{1/3})$.
	Since $\ell_m \geq \varepsilon m$, this implies $2 \leq q_m \leq \ell_m + 1$ for sufficiently large $m$, so that \cref{thm:sine_bound} applies.

	Inserting $q_m = q_{\mathrm{cont}, m} + O(1)$ into \cref{eq:Lambda_sin_expansion} and using $E_m'(q_{\mathrm{cont}, m}) = 0$, we have $E_m(q_m) = E_m(q_{\mathrm{cont}, m}) + O(m^{-4/3}) = C_{\sin} G(\rho, \mu_m)m^{-2/3} + O(m^{-4/3})$.
	All terms in the remainder become $O(m^{-1})$ for $q_m = \Theta(m^{1/3})$.
\end{proof}

\begin{proof}[Proof of \cref{thm:airy_asymptotics}]
	We consider the Kravchuk polynomial $\krav_{\ell_m +1}(x; m, \rho)$ associated with the \ac{DQI} matrix and define $\nu_m \coloneqq (\ell_m +1)/m$.
	We study the behavior of this polynomial near
	\begin{equation} \label{eq:X_+}
		X^+ = \bigg(\sqrt{\rho(m - \ell_m -1)} + \sqrt{(1 - \rho)(\ell_m +1)}\bigg)^2 = m \rho + m \sqrt{\rho(1 - \rho)}\Phi_{\rho}(\nu_m),
	\end{equation}
	and introduce the rescaled coordinate
	\begin{equation}
		\tau_m(x) \coloneqq \frac{x - X^+}{m^{1/3}\alpha(\rho)G(\rho, \nu_m)}.
	\end{equation}
	We combine Li and Wong's asymptotic expansion of Kravchuk polynomials in terms of Hermite polynomials~\cite{li2000UniformAsymptotic} with a uniform Airy approximation for the latter~\cite{johnstone2012FastApproach}.
	Combining these expansions requires matching their respective coordinates and controlling their leading coefficients.
	In particular, we need to establish that the estimates are uniform in $\nu_m$.
	Furthermore, we use the reflection symmetry of Kravchuk polynomials to extend Li and Wong's expansion to $\rho > 1/2$.
	These steps are carried out in \cref{app:thm_airy}, where we obtain
	\begin{equation} \label{eq:kravchuk_airy_expansion}
		\krav_{\ell_m +1} (x; m, \rho) = \Pi_m(x)\left[ \Ai(\tau_m(x)) + O(m^{-1/3}) \right],
	\end{equation}
	where $\Pi_m(x) \neq 0$ and $\Ai$ denotes the Airy function.
	For $\tau_m(x) \in [-3, 0)$ and all admissible $\ell_m/m$ the implicit constant only depends on $\rho$ and $\varepsilon$.

	We define $\tau_{\max} = \tau_m\left(x_{\max}\right)$ to be the coordinate which is associated with the largest zero of $\krav_{\ell_m +1}(x; m, \rho)$.
	By \cref{prop:finite_upper_bound}, $x_{\max} < X^+$, hence $\tau_{\max} < 0$.
	On the other hand, \cref{thm:asymptotic_optimal_sine} implies $\tau_{\max} \geq -C_{\sin} + O(m^{-1/3})$, with positive $C_{\sin} < 3$.
	Hence, $\tau_{\max} \in [-3, 0)$ for sufficiently large $m$, and evaluating the uniform expansion from~\cref{eq:kravchuk_airy_expansion} at $x_{\max}$, we obtain, since the left-hand side vanishes,
	\begin{equation}
		\Ai(\tau_{\max}) = O(m^{-1/3}).
	\end{equation}
	Since $a_1$ is the only zero of the Airy function in $[-3, 0]$ and is simple, this implies $\tau_{\max} = a_1 + O(m^{-1/3})$, giving
	\begin{equation}
		\bar{\lambda}^{(m, \ell_m, \rho)}_{\max} = \Phi_\rho(\nu_m) + a_1 G(\rho, \nu_m) m^{-2/3}+ O(m^{-1}).
	\end{equation}
	As $\Phi_{\rho}$ and $G(\rho, \argdot)$ have bounded derivatives in the parameter interval under consideration, replacing $\nu_m$ by $\mu_m$ changes the expression by $O(m^{-1})$, proving the claim.
\end{proof}

\subsection{Comparison with existing lower bounds} \label{sec:comparison_bounds}
Combining the sine lower bound from~\cref{thm:sine_bound} with the Kravchuk relation given in \cref{lemma:dqi_kravchuk_relation} immediately gives a $q$-dependent lower bound on the largest zero of the Kravchuk polynomial of degree $k$, $\krav_{k}(x; m, \rho)$.
For $2 \leq q \leq k \leq m$, we have
\begin{equation}
	x_{\max}^{(m, k, \rho)} \geq x_{\sin}^{(m, k, \rho)}(q) \coloneqq m \rho + \sqrt{\rho(1-\rho)} \lambda_{\sin}^{(m, k-1, \rho)}(q).
\end{equation}
We finish this section by comparing this lower bound with corresponding bounds found in the literature, which include both elementary inequalities~\cite{levenshtein1983BoundsPackings,jooste2014BoundsZeros} and bounds given in terms of zeros of Hermite polynomials~\cite{levenshtein1998UniversalBounds,area2012ZerosClassical}.

\citet[Corollary~5.20]{levenshtein1998UniversalBounds} and \citet{area2012ZerosClassical} derive lower bounds for $x_{\max}^{(m, k, \rho)}$ in terms of the largest zero of a Hermite polynomial of degree $k$.
Levenshtein's bound, stated for $\rho = 1/v$, $v \in \ZZ_{\geq 2}$, also converges to the expression corresponding to the semicircle law, with a leading correction of order $m^{-2/3}$.
However, its leading-order coefficient depends on the problem parameters differently from the factor $G(\rho, \mu_m)$ shared by the exact zero and the sine bound.
For the parameters considered, we observe that Levenshtein's bound is slightly tighter for small values of $k/m$, while the converse holds for larger values of $k/m$.
The bound of Area et al.\ is weaker than Levenshtein's where both apply.

\citet{jooste2014BoundsZeros} obtain elementary bounds on the extreme zeros of Kravchuk polynomials for $k \geq 2$ using interlacing properties.
Their results imply $x_{\max}^{(m, k, \rho)}> m\rho + k -1$ for $0 < \rho < 1 - k/m$.
While being particularly simple, this bound does not recover the semicircle law as $m \to \infty$ with $k/m$ fixed.

\citet[Eq. (6.25), in Russian]{levenshtein1983BoundsPackings}, reproduced in~\cite[p.~131]{krasikov2009ZerosDiscrete}, gives an elementary finite-size lower bound for the largest Kravchuk zero in the symmetric case, $\rho = 1/2$.
It converges to the correct limit as $m \to \infty$, but with a leading correction of order $m^{-1/3}$.
We show in \cref{app:levenshtein} that our sine lower bound is tighter (with an explicit prescription for the choice of $q$) for all finite instances in the parameter regime where Levenshtein's bound is valid.
To our knowledge, the sine bound is thus the only elementary lower bound that captures the $m^{-2/3}$ correction.

\section{DQI-Prange gap for finite-size instances of OPI}\label{sec:opi_advantage}
The \acf{OPI} problem serves as the benchmark for demonstrating \ac{DQI}'s advantage over classical algorithms \cite{jordan2025OptimizationDecoded}.
Accordingly, we use the same problem to show the performance gap that \ac{DQI} provides for finite parameters, taking Prange's algorithm as our classical benchmark.
This choice follows the original paper~\cite{jordan2025OptimizationDecoded}, where Prange's algorithm gives the strongest performance among the classical methods used for the asymptotic parameter regime considered by the authors.
The performance gaps established in our work are therefore relative to the expected performance of this specific benchmark and do not establish a direct advantage over arbitrary polynomial-time algorithms.

The \ac{OPI} problem is defined as follows.
\begin{problem}[\Acl{OPI}]\label[problem]{prob:OPI}\leavevmode
\begin{description}[font=\normalfont\itshape, labelwidth=\widthof{\itshape Output:}, leftmargin=!, labelsep=0.8em, nosep, topsep=0.3\baselineskip]
	\item[Input:] A prime $p$, a positive integer $n < p-1$, and subsets $F_1, \dots, F_{p-1} \subset \FF_p$.
	\item[Output:] A polynomial $Q \in \FF_p[y]$ of degree $\deg(Q) < n$ maximizing the number of satisfied constraints
	      \begin{equation*}
		      s(Q) \coloneqq \abs{\Set{i \in \Set{1, \dots, p-1} : Q(i) \in F_i}}.
	      \end{equation*}
\end{description}
\end{problem}
\noindent
In what follows, we consider the case where $\abs{F_i} = r$ for all $i \in \Set{1, \dots, p-1}$.
For the comparison with Prange's algorithm, we assume that these sets are chosen independently and uniformly from the $r$-element subsets of $\FF_p$.
This makes explicit the random-instance assumption underlying the Prange benchmark \cite[Sec.~8.3, Supplementary information]{jordan2025OptimizationDecoded}.

\Ac{OPI} is a special case of max-LINSAT over $\FF_p$ with $m = p-1$ constraints.
Moreover, the corresponding polynomial evaluation vectors form a Reed--Solomon code of length $m$ and dimension $n$, whose dual code has a minimum distance of $d^{\perp} = n+1$.
In this setting, \ac{DQI} can be applied with $\ell = \lfloor (n-1)/2 \rfloor$, ensuring $2\ell+1<d^\perp=n+1$.
An instance of \ac{OPI} is called \emph{balanced} if $r = \lfloor p/2 \rfloor$, i.e.\ $\rho = m/(2(m +1))$.

Prange's algorithm selects $n$ distinct evaluation points independently of the target sets and uses interpolation to construct a polynomial satisfying the corresponding constraints.
The interpolation values are chosen from the corresponding target sets. It then checks how many of the remaining constraints this polynomial also satisfies.
The selected $n$ constraints are satisfied by construction, while each remaining constraint is satisfied with probability $\rho=r/p$, since its target set is independent of the interpolated polynomial.
Thus, the remaining $m-n$ constraints contribute $(m-n)\rho$ in expectation.
The expected number of satisfied constraints achieved by Prange's algorithm is therefore $\langle s \rangle_{\prange} \coloneqq n + (m-n)\rho$. We denote the corresponding fraction of satisfied constraints by $\bar{s}_{\prange} \coloneqq \langle s \rangle_{\prange}/m$.
Here, the expectation is taken over both the random target sets and the internal randomness of the algorithm.
In our analysis, we compare \ac{DQI} with Prange's algorithm for \ac{OPI} in the balanced case $r = \lfloor p/2 \rfloor$.

\begin{remark}
	\citet{khattar2025VerifiableQuantum} analyze an extended version of Prange's algorithm (XP) that can improve classical performance for \ac{OPI} over extension fields.
	However, specializing the affine-subspace allocation of this optimized Prange's algorithm~\cite[Sec.~IV.B.1]{khattar2025VerifiableQuantum} to the prime-field setting
	considered here yields the same expected fraction of satisfied constraints as Prange's original algorithm. We therefore retain the original classical benchmark in our work.
\end{remark}

Under the stated decoding assumptions, the DQI performance expression holds for every fixed choice of the target sets, so averaging over these sets leaves $\bar{s}_{\DQI}$ unchanged.
We define the difference between the expected fractions of satisfied constraints, averaged over the random target sets and the randomness of the algorithms, by
\begin{equation}
	\delta \coloneqq \bar{s}_{\DQI} - \bar{s}_{\prange}.
\end{equation}

For balanced \ac{OPI}, we have $m = p-1$ and $\rho = \tfrac{m}{2(m+1)}$, hence $\sqrt{\rho(1-\rho)} = \tfrac{\sqrt{m(m+2)}}{2(m+1)}$.
Using the identification between the \ac{DQI} performance and the principal eigenvalue of the \ac{DQI} matrix, we obtain
\begin{equation} \label{ineq:delta_expression}
	\delta = \frac{\sqrt{m(m+2)}\lambda_{\max}^{(m, \ell, \rho)} - n(m+2)}{2m(m+1)} \geq \frac{\sqrt{m(m+2)}\lambda_{\sin}^{(m, \ell, \rho)}(q) - n(m+2)}{2m(m+1)},
\end{equation}
where the inequality follows from the sine lower bound in \cref{thm:sine_bound} and holds for every support size $2 \leq q \leq \ell +1$ of the sine trial vector defined in \cref{eq:sine_vector}.
This allows us to certify finite-size performance gaps analytically, without numerical diagonalization.

We first apply this inequality to a family of finite \ac{OPI} instances approaching the parameter regime highlighted by \citet{jordan2025OptimizationDecoded}, obtaining an explicit gap exceeding $0.1$ for all $p \geq 83$ and exceeding $0.15$ for all $p \geq 1009$.
We then derive a more general analytical bound on the performance gap for balanced \ac{OPI}.

\subsection{Finite-size certificate near \texorpdfstring{$n/(p-1)=1/10$}{n/(p-1)=1/10}}
Jordan et al.\ propose the ratio $n/p \approx 1/10$ as a concrete challenge for classical algorithms
to match the performance of \ac{DQI}~\cite[Fig.~3]{jordan2025OptimizationDecoded}.
We investigate which advantage over the Prange benchmark can be certified for finite-size instances approaching this regime.

For finite \ac{OPI} instances, there are exactly $p-1$ constraints, one for each nonzero element of $\mathbb{F}_p$.
We therefore parametrize the instances by the ratio $n/(p-1)$ of the number of polynomial coefficients to the number of constraints, which has the same asymptotic limit as $n/p$.
Moreover, since $n$ must be an integer, the ratio $n/(p-1)$ changes in steps of $1/(p-1)$. Hence, we choose $n$ so that this ratio approaches $1/10$ from above as $p$ increases.

The following proposition shows that the fixed support sizes $q=4$ and $q=11$ suffice to certify performance gaps exceeding
$0.10$ and $0.15$, respectively, for sufficiently large instances.

\begin{proposition} \label[proposition]{prop:sine_delta_gap}
	Let $p$ be prime, set $m = p-1$ and define $\ell = \lceil \tfrac{m}{20} \rceil$ and $n = 2 \ell +1$ so that
	\begin{equation}
		\frac{1}{p-1} \leq \frac{n}{p-1} - \frac{1}{10} < \frac{3}{p-1}.
	\end{equation}
	In the balanced \ac{OPI} setting, where $\abs{F_i} = r = (p-1)/2$ for all $i$, the following hold:
	\begin{enumerate}
		\item[(i)] For $p \geq 83$, the sine-vector lower bound with $q = 4$ certifies
		      \begin{equation}
			      \bar{s}_{\DQI} > \bar{s}_{\prange} + 0.10.
		      \end{equation}
		\item[(ii)] For $p \geq 1009$, the sine-vector lower bound with $q = 11$ certifies
		      \begin{equation}
			      \bar{s}_{\DQI} > \bar{s}_{\prange} + 0.15.
		      \end{equation}
	\end{enumerate}
\end{proposition}

\begin{proof}
	\leavevmode
	\begin{enumerate}
		\item[(i)] As $p \geq 83$, we have $\ell \geq 5$.
		      Hence, $q = 4$ satisfies the condition $2 \leq q \leq \ell +1$ of \cref{thm:sine_bound}.

		      Writing $c \coloneqq \cos \left( \frac{\pi}{5} \right)$, the sine vector with $q = 4$ provides a lower bound on the gap given by
		      \begin{equation}
			      \delta_{\sin, 4}(p, n) \coloneqq
			      \frac{c \sqrt{m(m+2)} \left(a_{\ell-2}+a_\ell\right)
				      - m(2\ell+1) - 2\ell - 5}{2m(m+1)},
		      \end{equation}
		      where $a_\ell = \sqrt{\ell(m-\ell+1)}$.

		      For $m \geq 100$, the preceding expression is increasing in the real variable $\ell$ on $[m/20, m/20+1]$, since the derivative of its numerator is bounded below by
		      \begin{equation}
			      \left( \frac{4 \sqrt{10}}{5} \cos \frac{\pi}{5} - 2\right) m-2>0,
		      \end{equation}
		      using $\ell\leq m/10$.
		      Evaluating at $\ell = m/20$ and using $\sqrt{m(m+2)} \geq m$, we obtain
		      \begin{equation}
			      2 m(m+1) \delta_{\sin, 4}(p, n) >
			      \frac{cm}{20} \left[\sqrt{(m-40)(19m+60)} + m \sqrt{19}\right]
			      - \frac{m^2}{10} - \frac{11m}{10} - 5.
		      \end{equation}
		      Hence, the desired claim $\delta_{\sin, 4}(p, n) > 0.10$ follows if
		      \begin{equation}
			      \frac{c}{20} \left[ \sqrt{19 - \frac{700}{m} - \frac{2400}{m^2}}
				      + \sqrt{19} \right] >
			      \frac{3}{10} + \frac{13}{10m} + \frac{5}{m^2}.
		      \end{equation}
		      The left-hand side of the above inequality is strictly increasing with $m$, while the right-hand side is strictly decreasing.
		      Furthermore, the inequality is fulfilled for $m = 100$, proving the claim for $p \geq 101$.
		      For the remaining primes $p \in \Set{83, 89, 97}$, direct evaluation gives $\delta_{\sin,4}(p,n) \approx 0.106$, $0.105$ and $0.104$, respectively.

		\item[(ii)] Since $p \geq 1009$, we have $m \geq 1008$ and $\ell \geq 51$, so $q = 11$ is admissible.
		      Following the same steps as in part~(i), with $q = 11$ and $c = \cos(\pi/12)$, the desired inequality $\delta > 0.15$ follows if
		      \begin{equation}
			      \frac{c}{20}
			      \left[
				      \sqrt{19-\frac{3220}{m}-\frac{36000}{m^2}}
				      +\sqrt{19}
				      \right]
			      >
			      \frac{2}{5}+\frac{7}{5m}+\frac{12}{m^2}.
		      \end{equation}
		      Again, the left-hand side is strictly increasing with $m$, while the right-hand side is strictly decreasing.
		      At $m=1000$, the left-hand side exceeds $0.4021$, whereas the right-hand side equals $0.401412$.
		      The inequality therefore holds for all $m\geq1000$, and in particular for every prime $p\geq1009$.
	\end{enumerate}
\end{proof}

For comparison, the numerically computed gap for this family of instances is $0.113$ at $p = 83$ and $0.153$ at $p = 1009$, while the semicircle law predicts $(\sqrt{19}-1)/20 \approx 0.168$ at $n/(p-1) = 0.1$.
The difference is thus a genuine finite-size effect, which is well captured by our bound.

\subsection{Finite-size certificate for general parameters}\label{subsec:general_param}

\Cref{prop:sine_delta_gap} above certifies a finite-size performance gap in the parameter regime near $n/(p-1) = 1/10$.
We now consider more general choices of parameters in balanced \ac{OPI}.
Instead of using a fixed support size $q$, we derive an analytical prescription for the support size, leading to an explicit lower bound $\delta_{\sin}(p, n)$ on the performance gap.

\begin{theorem}\label[theorem]{thm:delta_sin_bound}
	Let $p > 2$ be prime and let $5 \leq n < p-1$.
	Consider the balanced \ac{OPI} setting with $r = (p-1)/2$ and set $\ell_n \coloneqq \lfloor (n-1)/2 \rfloor$.
	Define
	\begin{equation}
		\label{eq:q_star_Gn}
		q_*(n) \coloneqq \left\lceil (2 \pi^2 \ell_n)^{1/3} -1 \right\rceil \quad \text{and} \quad H_n \coloneqq 2 - 3 \left(\frac{\pi^2}{4}\right)^{1/3}\ell_n^{-2/3} + \frac{2}{\ell_n}.
	\end{equation}
	Then, the sine vector provides an explicit lower bound on the gap between the performances of \ac{DQI} and Prange, given by
	\begin{equation}
		\delta > \delta_{\sin}(p, n) \coloneqq \frac{H_n \sqrt{\ell_n(p-1-\ell_n)} - 2\ell_n -2 - \frac{2\ell_n+q_*(n)+3}{p-1}}{2p}.
		\label{eq:analytical_delta_sin}
	\end{equation}
\end{theorem}

\begin{proof}
	In the \ac{OPI} setting, set $m = p-1$, $\rho = \tfrac{m}{2(m+1)}$ and use $\ell \equiv \ell_n$ for brevity of notation.
	We lower bound the square-root term of $\lambda_{\sin}^{(m, \ell, \rho)}(q)$ from Eq.~\eqref{eq:sine_bound} by
	\begin{equation}
		\sqrt{(\ell -q +2)(m-\ell + q -1)} + \sqrt{\ell(m - \ell + 1)} > \sqrt{\ell(m-\ell)} \left(1 + \sqrt{1- \frac{q-2}{\ell}} \right).
	\end{equation}
	Using $\sqrt{m(m+2)} \geq m$, $\cos x \geq 1- x^2/2$ and $\sqrt{1-y} \geq 1-y$ and dropping positive terms, we obtain
	\begin{equation}
		\sqrt{m(m+2)}\lambda_{\sin}^{(m, \ell, \rho)}(q) > 2 \ell -q +1 + m\sqrt{\ell(m- \ell)} \left(2 - f_\ell(q)\right),
	\end{equation}
	where
	\begin{equation}
		\label{eq:f_ell}
		f_\ell(q) \coloneqq \frac{q-2}{\ell} + \frac{\pi^2}{(q+1)^2}.
	\end{equation}
	Since $n \geq 5$, we have $\ell = \ell_n \geq 2$, so that $H_n>0$.
	Moreover, $f_\ell$ is strictly convex, since $f''_{\ell}(q) = \frac{6\pi^2}{(q+1)^4} > 0$, and its unique minimum is at
	\begin{equation}
		q_{\mathrm{cont}}=(2\pi^2\ell)^{1/3}-1.
	\end{equation}
	For $\ell\ge2$, we have $2<q_{\mathrm{cont}}<\ell+1$, so this point is the unique minimizer over the admissible interval $2\leq q\leq \ell+1$.

	The choice $q_*(n)=\lceil q_{\mathrm{cont}}\rceil$ defined in
	Eq.~\eqref{eq:q_star_Gn} therefore satisfies $3\le q_*(n)\le\ell+1$.
	Moreover, $q_{\mathrm{cont}}\le q_*(n)<q_{\mathrm{cont}}+1$,
	and $f_{\ell}$ is increasing on $[q_{\mathrm{cont}},\infty)$.

	Hence we have
	\begin{equation}
		f_\ell(q_*(n)) < f_\ell(q_{\rm{cont}}) + \frac{1}{\ell_n} = 2 - H_n,
	\end{equation}
	implying $2- f_\ell(q_*(n)) > H_n$.

	The preceding estimates, together with \cref{ineq:delta_expression} and $n \leq 2 \ell +2$, imply
	\begin{equation}
		\begin{aligned}
			\delta & > \frac{2\ell - q_*(n) + 1 + (p-1)\sqrt{\ell(p-1 - \ell)}H_n - n(p+1)}{2(p-1)p}           \\
			       & \geq \frac{H_n \sqrt{\ell_n(p-1-\ell_n)} - 2\ell_n -2 - \frac{2\ell_n+q_*(n)+3}{p-1}}{2p} \\
			       & = \delta_{\sin}(p,n).
		\end{aligned}
	\end{equation}
\end{proof}

\begin{figure}[htbp]
	\centering
	\resizebox{0.7\linewidth}{!}{%
		\input{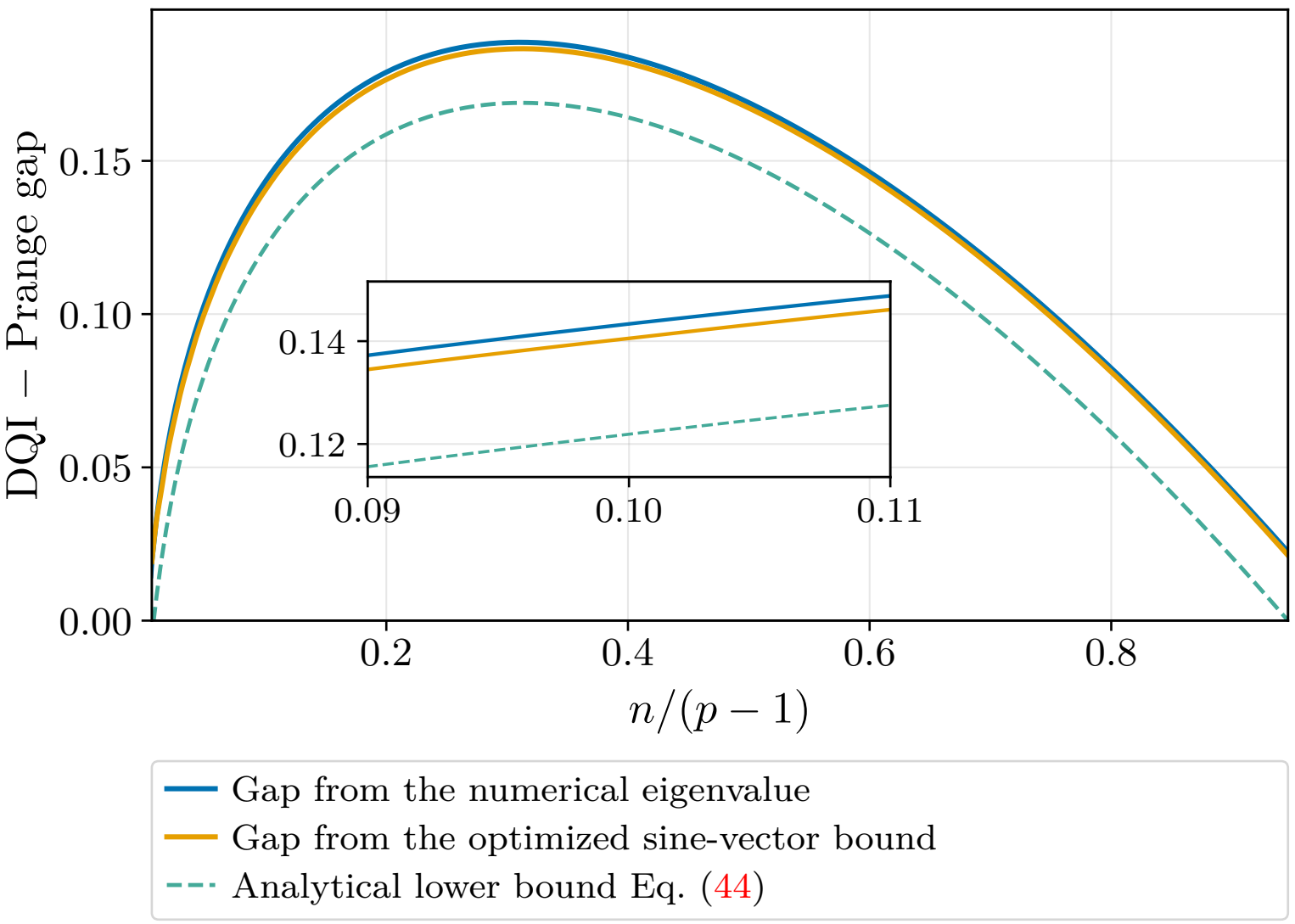}
	}

	\caption{Comparison of the \ac{DQI}--Prange performance gap with its finite-size lower bounds for balanced \ac{OPI} over $\FF_{509}$ ($m = 508$).
		The solid blue curve shows the gap computed using the numerically determined principal eigenvalue of the \ac{DQI} matrix.
		The solid orange curve shows the gap obtained from the sine-vector lower bound~\eqref{eq:sine_bound}, with the support size $q$ optimized for each $n$.
		The dashed curve gives the explicit analytical lower bound $\delta_{\sin}(p, n)$ from \cref{thm:delta_sin_bound}.
		The inset highlights the region near $n/(p-1) = 1/10$, where $\delta_{\sin}\approx 0.122$, consistent with \cref{prop:sine_delta_gap}.}
	\label{fig:lower-bound-prange}
\end{figure}

\Cref{fig:lower-bound-prange} illustrates the performance gap between \ac{DQI} and Prange's algorithm for balanced \ac{OPI} over $\FF_{509}$.
We compare the gap obtained from the numerically computed principal eigenvalue with the gap obtained from the sine-vector lower bound, optimized over the support size $q$, and the fully analytical bound $\delta_{\sin}(p, n)$ from \cref{thm:delta_sin_bound}.
While the analytical bound is more conservative, it still certifies a gap exceeding $1/10$ in the regime near $n/(p-1) = 1/10$, in agreement with \cref{prop:sine_delta_gap}.

More generally, whenever $\delta_{\sin}(p, n) > 0$, \cref{thm:delta_sin_bound} certifies a positive performance gap between \ac{DQI} and Prange's algorithm without numerical diagonalization or optimization over the support size $q$.
If $\delta_{\sin}(p, n) \leq 0$, the bound is inconclusive about the sign of the actual performance gap.

These certificates establish a comparison of \ac{DQI} with Prange's algorithm, not with arbitrary classical polynomial-time algorithms.
This matters in particular for small sizes.
For random balanced \ac{OPI} instances with $n/p \approx 0.1$, classical heuristics have been observed to match or exceed the expected performance of \ac{DQI} up to $m \approx 400$, while remaining below it at $m = 4000$~\cite[Sec.~6]{mazumder2026discoveringnewproblemsdecoded}.
Where such a crossover occurs is a finite-size question that asymptotic statements cannot answer.
The explicit bounds derived in this work provide the \ac{DQI} side of such a comparison.

\section{Conclusion}
In this work, we have investigated the finite-size performance of \ac{DQI}, extending the asymptotic analysis of \citet{jordan2025OptimizationDecoded} by obtaining explicit upper and lower bounds on the largest eigenvalue of the matrix governing its performance.
Based on the connection between the principal eigenvalue of the \ac{DQI} matrix and the largest zero of Kravchuk polynomials, we give an explicit upper bound for the optimal performance of \ac{DQI} in finite-size instances and characterize the convergence to its limiting semicircle law as the number $m$ of constraints tends to infinity.
We find that the fraction of satisfied constraints approaches its semicircle-law limit with a leading correction of order $m^{-2/3}$, quantifying the convergence observed numerically by Jordan et al.
This correction decays slowly, so that the semicircle law is accurate for large instances only.
Our work provides bounds for all instances.
By providing an explicit trial vector, we obtain a lower bound on the optimal \ac{DQI} performance which asymptotically reproduces both the $m^{-2/3}$ scaling and the parameter dependence of the leading correction, up to a constant factor of about $1.09$.
As a corollary, our construction also yields an elementary lower bound on the largest zero of Kravchuk polynomials that, to the best of our knowledge, has not previously appeared in the literature.
These zeros enter the linear programming bounds of coding theory~\cite{mceliece1977NewUpper,levenshtein1998UniversalBounds}.

The principal eigenvalue of the \ac{DQI} matrix of a single instance is easily computed numerically.
Our closed-form bounds serve three further purposes.
First, they hold for all instance sizes at once and thus turn the asymptotic statements into finite-size guarantees.
Second, the sine vector provides explicit amplitudes for the \ac{DQI} state preparation with a guaranteed performance.
Third, they can be inserted into performance analyses that account for effects beyond the idealized setting considered here, e.g., imperfect decoding~\cite{gao2026WeightedPerformance} and noisy implementations~\cite{bu2026DecodedQuantum}.

As a concrete application, we use our sine lower bound to derive an analytical lower bound on the performance gap between \ac{DQI} and Prange's algorithm for balanced \ac{OPI}.
For an explicit family of \ac{OPI} instances approaching the regime $n/p \approx 1/10$ proposed by Jordan et al.\ as a challenge to the classical algorithms community, we show that the expected fraction of constraints satisfied by \ac{DQI} exceeds that of Prange's algorithm by more than $0.1$ for all primes $p \geq 83$ and by more than $0.15$ for all $p \geq 1009$.

Several questions remain open.
Rosmanis~\cite{rosmanis2026NearlyLinearTime} and Khattar et al.~\cite{khattar2025VerifiableQuantum} have improved the efficiency of \ac{DQI} implementations, using different approaches to state preparation.
It would be interesting to investigate what savings the explicit structure of our sine-vector coefficients may offer during state preparation.
In another direction, Bu et al.~\cite{bu2026multivariatedecodedquantuminterferometry} extend \ac{DQI} to a weighted optimization setting by using multivariate polynomials during the state preparation.
The performance of their algorithm is also governed by the largest eigenvalue of a matrix, although the corresponding spectral problem is more complicated than the tridiagonal one considered here.
A natural question is whether similarly sharp finite-size bounds and potential analogues of the $m^{-2/3}$ scaling established here can be obtained in these higher-dimensional settings.

\begin{acknowledgements}
	We thank Giovanna Turvani and Deborah Volpe for discussions.
	This work has been funded by the City of Hamburg (Behörde für Wirtschaft und Innovation) through the Hamburgische Investitions- und Förderbank (IFB Hamburg) within the program ``Programm für Innovation (PROFI) -- Modul PROFI Transfer'' via the joint project PIFTQC 
	and 
	by Fujitsu Germany GmbH as part of the endowed professorship ``Quantum Inspired and Quantum Optimization''.
\end{acknowledgements}

\section*{Author contributions}
A.S.\ and D.H.\ developed the mathematical results and prepared the first draft of the manuscript, with D.H.\ taking the lead on the spectral analysis and A.S.\ on the analysis of finite-size performance guarantees for \ac{OPI}.
M.K.\ supervised the project.
All authors regularly discussed the results and wrote the final manuscript together.

Large language models were used to assist with literature research, mathematical derivations, checking and refinement of the figures, and the refinement of the wording and structure of the manuscript.
In particular, they assisted in identifying bounds on Kravchuk zeros in the literature, understanding the existing asymptotic theory of Kravchuk polynomials, and adapting the corresponding arguments to obtain the uniform remainder estimates established in \cref{app:thm_airy}.
The authors take full responsibility for the correctness of the results and their presentation.

\bibliographystyle{myapsrev4-2}
\phantomsection
\addcontentsline{toc}{section}{References}
\bibliography{bibliography, mk}

\appendix
\section{Uniform Airy expansion of Kravchuk polynomials} \label[appendix]{app:thm_airy}

Airy-type asymptotic expansions for the extreme zeros of Kravchuk polynomials were previously obtained by Zhu and Li~\cite[Theorem 2]{zhu2006AsymptoticExpansions}, building on the uniform asymptotic theory of Li and Wong~\cite{li2000UniformAsymptotic}.
However,~\citet{zhu2006AsymptoticExpansions} state an expansion for fixed $\nu = (\ell_m +1)/m$, without explicitly establishing uniformity of the remainder estimate as this ratio varies.
Since our setting allows $\ell_m/m$ to vary with $m$, we establish the Airy approximation needed in the proof of \cref{thm:airy_asymptotics}, with a remainder estimate that is uniform as $\ell_m/m$ varies in a compact subinterval of $(0, 1 - \rho)$.

Our approach uses the asymptotic machinery of Li and Wong, who obtain a uniform asymptotic expansion of Kravchuk polynomials in terms of the Hermite polynomials and their derivatives.
Combining this expansion with an Airy approximation for Hermite polynomials allows us to obtain the desired approximation near the largest Kravchuk zero.

We first recall the relevant asymptotic expansions and use the reflection symmetry of Kravchuk polynomials to extend Li and Wong's results to arbitrary $\rho \in (0, 1)$.
We then match the Airy coordinate arising from the Hermite expansion with our coordinate $\tau_m(x)$ and establish the needed bounds on the coefficients appearing in the expansion.

\subsection{Preparatory results}

We first adapt the Airy approximation for Hermite functions from~\cite{johnstone2012FastApproach} to the form needed to apply Li and Wong's asymptotic expansion.
We use the probabilists' Hermite polynomials, defined as
\begin{equation}
	\He_k(x) = (-1)^k e^{\frac{x^2}{2}} \frac{d^k}{dx^k} e^{-\frac{x^2}{2}}.
\end{equation}

\begin{lemma}[Airy expansion for Hermite polynomials] \label[lemma]{lemma:olver_airy_hermite}
	There exist positive real numbers $h_k$ such that, for $u = 2 \sqrt{k} + \xi k^{-1/6}$,
	\begin{equation}
		\begin{aligned}
			e^{-u^2/4}\He_k(u)                    & = h_k \left[\Ai(\xi) + O(k^{-1/3})\right], \\
			\frac{e^{-u^2/4}}{\sqrt{k}} \He'_k(u) & = h_k \left[\Ai(\xi) + O(k^{-1/3})\right]
		\end{aligned}
	\end{equation}
	as $k \to \infty$, uniformly for $\abs{\xi}\leq 4$.
\end{lemma}

\begin{proof}
	Let $H_k(y) = 2^{k/2}\He_k(\sqrt{2}y)$ denote the physicists' Hermite polynomial and set
	\begin{equation}
		\phi_k(y) = \frac{e^{-y^2/2}H_k(y)}{(\sqrt{\pi}2^kk!)^{1/2}}, \quad y_k = \sqrt{2k +1}, \quad \delta_k = 2^{-1/2}k^{-1/6}.
	\end{equation}
	By~\cite[Proposition 1]{johnstone2012FastApproach}, the rescaled function
	\begin{equation}
		\bar{\phi}_k(s) \coloneqq (2k)^{1/4}\delta_k\phi_k(y_k + \delta_k s)
	\end{equation}
	satisfies, uniformly for $\abs{s} \leq 5$,
	\begin{equation}
		\bar{\phi}_k(s) = \Ai(s) + O(k^{-2/3}), \quad \bar{\phi}'_k(s) = \Ai'(s) + O(k^{-2/3}).
	\end{equation}
	We define
	\begin{equation}
		h_k \coloneqq \frac{\pi^{1/4} \sqrt{k!}}{(2k)^{1/4} \delta_k} > 0, \quad s_k \coloneqq \frac{u/\sqrt{2} - y_k}{\delta_k}
	\end{equation}
	to obtain the identities
	\begin{equation}
		e^{-u^2/4}\He_k(u) = h_k \bar{\phi}_k(s_k), \quad \frac{e^{-u^2/4}}{\sqrt{k}} \He'_k(u) = h_k \left[\frac{u}{2 \sqrt{k}} \bar{\phi}_k(s_k) + k^{-1/3} \bar{\phi}'_k(s_k)\right].
	\end{equation}
	With $u$ as defined in the statement of the lemma, we have $s_k = \xi + O(k^{-1/3})$ with $\abs{s_k} \leq 5$ for sufficiently large $k$ and $u/(2 \sqrt{k}) = 1 + O(k^{-2/3})$.
	Since $\Ai$ and $\Ai'$ are bounded on $[-5, 5]$, the claim follows.
\end{proof}

We proceed by recalling the asymptotic expansion of Kravchuk polynomials in terms of Hermite polynomials derived by Li and Wong in Ref.~\cite{li2000UniformAsymptotic}.
In this expansion, the argument of the Hermite polynomials and the coefficients of the expansion are determined through relations between the saddle points of two phase functions.
We introduce the relevant quantities below.
Define
\begin{equation}
	\sigma \coloneqq \frac{\rho}{1-\rho}, \qquad \nu \coloneqq \frac{j}{m}, \qquad t \coloneqq \frac{x}{m},
\end{equation}
and the turning points
\begin{equation}
	t_\pm = \left( \sqrt{\rho(1 - \nu)} \pm \sqrt{(1 - \rho)\nu} \right)^2.
\end{equation}
Define the phase functions
\begin{equation}
	F(w, t) \coloneqq (1 - t) \log(1 - w) + t\log(\sigma +w) - \nu \log w, \qquad \Psi(z, \beta) = -\log z + \beta z - \frac{z^2}{2},
\end{equation}
where all logarithms are taken on their principal branches.

The saddle points $w_\pm$ and $z_\pm$ of the phase functions are determined by $\partial_w F(w_\pm, t) = 0$ and $\partial_z \Psi(z_\pm, \beta) = 0$.
For $t_- < t < t_+$ and $\beta \in (-2, 2)$, both pairs of saddle points form complex conjugate pairs, where the subscripts indicate the signs of their imaginary parts.

\begin{lemma}[Li and Wong~\cite{li2000UniformAsymptotic}] \label[lemma]{lemma:li_wong}
	Fix $\rho \in (0, 1/2]$ and assume that $0 < \nu < 1 - \rho$ and $t_- < t < t_+$.
	Then the Kravchuk polynomial admits the expansion
	\begin{equation}
		\krav_j(x; m, \rho) = E_{m, j}(t) \left[a_0 \He_j(\beta \sqrt{j}) + \frac{b_0}{\sqrt{j}} \He_j'(\beta \sqrt{j}) + \mathcal{E}_j\right],
	\end{equation}
	with a non-vanishing prefactor $E_{m, j}(t)$ and a remainder satisfying
	\begin{equation} \label{eq:remainder_estimate}
		\abs{\mathcal{E}_j} \leq \frac{C_1}{j} \abs{\He_j(\beta \sqrt{j})} + \frac{C_2}{j^{3/2}}\abs{\He_j'(\beta \sqrt{j})}.
	\end{equation}
	The constants $C_1$ and $C_2$ can be chosen uniformly for $t$ and $\nu$ in compact subintervals of $(0, 1)$.

	The parameter $\beta \in (-2, 2)$ appearing in the expansion satisfies
	\begin{equation} \label{eq:phase_matching}
		\frac{F(w_+, t) - F(w_-, t)}{\nu} = \Psi(z_+, \beta) - \Psi(z_-, \beta),
	\end{equation}
	and the real coefficients $a_0$ and $b_0$ satisfy
	\begin{equation} \label{eq:coefficient_relation}
		(a_0 + b_0 z_\pm)^2 = \frac{\nu}{1 - \nu}(1 - w_\pm)(\sigma + w_\pm)\frac{z_\pm(z_+ - z_-)}{w_\pm(w_+ - w_-)}.
	\end{equation}
\end{lemma}

\begin{proof}
	The expansion and the uniform remainder estimate follow from \cite[Eqs.~(5.14) and (5.18)]{li2000UniformAsymptotic}, where we use that their function $V_j$ is equal to $\He_j$ and absorb the different normalization of the Kravchuk polynomials into the prefactor $E_{m, j}(t)$.

	The phase-matching condition in \cref{eq:phase_matching} is given by \cite[Eq.~(4.10)]{li2000UniformAsymptotic}, with $\beta \in (-2, 2)$ for $t_- < t < t_+$ (see pp.~177--178).

	By \cite[Eqs.~(5.11)--(5.13)]{li2000UniformAsymptotic}, the coefficients $a_0$ and $b_0$ satisfy
	\begin{equation}
		\Phi(z_\pm) = a_0 + b_0 z_\pm,
	\end{equation}
	where $\Phi$ is the function introduced in \cite[Eq.~(4.27)]{li2000UniformAsymptotic}.
	These coefficients are real by \cite[Eq.~(6.6)]{li2000UniformAsymptotic}, and the claimed relation in \cref{eq:coefficient_relation} follows from \cite[Eq.~(6.10)]{li2000UniformAsymptotic}.

	The results from \cite[Section~6]{li2000UniformAsymptotic} also apply to the case $\rho = 1/2$, as explicitly noted on p.~177 therein.
\end{proof}

Li and Wong state their results for $\rho \in (0, 1/2]$, referring to the reflection symmetry of Kravchuk polynomials for arbitrary $\rho \in (0,1)$.
However, for this work we need both the expansion itself and the phase-matching and coefficient relations (\cref{eq:phase_matching,eq:coefficient_relation}) for arbitrary $\rho \in (0, 1)$.
We proceed by showing that these relations are preserved under reflection.

\begin{lemma} \label[lemma]{lemma:li_wong_all_rho}
	The statements in \cref{lemma:li_wong} above also hold for $1/2 < \rho < 1$.
\end{lemma}

\begin{proof}
	We will use the reflection symmetry of Kravchuk polynomials
	\begin{equation}
		\krav_j(x; m, \rho) = (-1)^j\krav_j(m - x; m, 1 - \rho).
	\end{equation}
	We define the reflected quantities
	\begin{equation}
		\widehat{\rho} \coloneqq 1 - \rho, \qquad \widehat{\sigma} \coloneqq \frac{\widehat{\rho}}{1 - \widehat{\rho}} = \frac{1}{\sigma}, \qquad \widehat{x} \coloneqq m - x, \qquad \widehat{t} \coloneqq \widehat{x}/m = 1 - t.
	\end{equation}
	The reflected turning points are given by
	\begin{equation}
		\widehat{t}_\pm \coloneqq \left(\sqrt{\widehat{\rho}(1 - \nu)} \pm \sqrt{(1 - \widehat{\rho})\nu}\right)^2  = 1 - t_\mp.
	\end{equation}
	Let $\rho \in (1/2, 1)$, and assume that $0 < \nu < 1 - \rho$ and $t_- < t < t_+$.
	Then,
	\begin{equation}
		\begin{aligned}
			 & \widehat{\rho} \in (0, 1/2],                  \\
			 & 0 < \nu < 1- \rho < \rho = 1 - \widehat{\rho}, \\
			 & \widehat{t}_- < \widehat{t} < \widehat{t}_+,
		\end{aligned}
	\end{equation}
	and hence we can use \cref{lemma:li_wong} to obtain the expansion
	\begin{equation}
		\begin{aligned}
			\krav_j(x; m, \rho) = (-1)^j \krav_j(\widehat{x}; m , \widehat{\rho})
			 & = (-1)^j\widehat{E}_{m, j}(\widehat{t})\left[\widehat{a}_0 \He_j(\widehat{\beta}\sqrt{j}) + \frac{\widehat{b}_0}{\sqrt{j}} \He_j'(\widehat{\beta}\sqrt{j}) + \widehat{\mathcal{E}}_j\right]     \\
			 & = \widehat{E}_{m, j}(\widehat{t})\left[\widehat{a}_0 \He_j(-\widehat{\beta}\sqrt{j}) - \frac{\widehat{b}_0}{\sqrt{j}} \He_j'(-\widehat{\beta}\sqrt{j}) + (-1)^j \widehat{\mathcal{E}}_j\right],
		\end{aligned}
	\end{equation}
	where we used $(-1)^j \He_j(u) = \He_j(-u)$ and $(-1)^{j-1}\He_j'(u) = \He_j'(-u)$.
	We identify
	\begin{equation}
		E_{m, j}(t) \coloneqq \widehat{E}_{m, j}(1 -t), \qquad \beta \coloneqq - \widehat{\beta}, \qquad a_0 \coloneqq \widehat{a}_0, \qquad b_0 \coloneqq - \widehat{b}_0, \qquad \mathcal{E}_j \coloneqq (-1)^j \widehat{\mathcal{E}}_j,
	\end{equation}
	and show that they fulfill the properties stated in \cref{lemma:li_wong}, namely
	\begin{enumerate}
		\item $E_{m, j}(t)$ is non-vanishing; \label{item:non_vanishing}
		\item $\abs{\mathcal{E}_j}$ is bounded as in \cref{eq:remainder_estimate}; \label{item:remainder_estimate}
		\item $\beta$ lies in $(-2, 2)$ and fulfills the phase relation in \cref{eq:phase_matching}; \label{item:phase_relation}
		\item $a_0$ and $b_0$ are real and fulfill the relation in \cref{eq:coefficient_relation}. \label{item:coefficient_relation}
	\end{enumerate}
	Points~\ref{item:non_vanishing} and~\ref{item:remainder_estimate} follow directly as $\widehat{E}_{m, j}(\widehat{t})$ and $\widehat{\mathcal{E}}_j$ have the stated properties and likewise it is clear that $\beta \in (-2, 2)$ and $a_0, b_0 \in \RR$.
	We continue by determining how the saddle points transform under reflection.
	Using the reflected phase function
	\begin{equation}
		\widehat{F}(\widehat{w}, \widehat{t}) \coloneqq (1 - \widehat{t})\log(1 - \widehat{w}) + \widehat{t} \log(\widehat{\sigma} + \widehat{w}) - \nu \log(\widehat{w}),
	\end{equation}
	we obtain
	\begin{equation}
		\partial_{\widehat{w}} \widehat{F}(-w/\sigma, 1-t) = - \sigma \partial_w F(w, t).
	\end{equation}
	Hence, the transformation $w \mapsto -w/\sigma$ maps saddle points of $F$ to saddle points of $\widehat{F}$.
	As $\sigma > 0$, this transformation reverses the sign of the imaginary part.
	By our naming convention for the saddle points, we hence have
	\begin{equation}
		\widehat{w}_\pm = -\frac{w_\mp}{\sigma}.
	\end{equation}
	By a similar treatment of the phase function $\Psi$, we obtain
	\begin{equation}
		\widehat{z}_\pm = - z_\mp.
	\end{equation}
	Taking care of the logarithmic branches\footnote{We have $\log(-w_\pm/\sigma) = \log(w_\pm) - \log(\sigma) \mp \i \pi$.}, we obtain
	\begin{equation}
		\widehat{F}(\widehat{w}_\pm, \widehat{t})= F(w_\mp, t) + (\nu-1) \log \sigma \mp \i \pi \nu \qquad \text{and} \qquad \Psi(\widehat{z}_\pm, \widehat{\beta}) = \Psi(z_\mp, \beta) \mp \i \pi.
	\end{equation}
	It follows that $\beta$ satisfies the phase-matching condition in \cref{eq:phase_matching}.
	Direct substitution of the reflected saddle points also shows that $a_0$ and $b_0$ fulfill the coefficient relation in \cref{eq:coefficient_relation}.
\end{proof}

\subsection{Uniform Kravchuk--Airy expansion}
We are now in a position to combine the preceding results to derive the uniform Airy expansion needed to determine the asymptotic behavior of the largest zero of the Kravchuk polynomial in \cref{thm:airy_asymptotics}.

\begin{lemma}[Uniform Kravchuk--Airy approximation] \label[lemma]{lemma:uniform_kravchuk_airy}
	Fix $\rho \in (0, 1)$ and $\varepsilon > 0$.
	For all sufficiently large $m$, let $\ell_m$ be an integer with $\varepsilon \leq \ell_m/m \leq 1- \rho-\varepsilon$ and set $\nu_m = (\ell_m +1)/m$.
	Define
	\begin{equation}
		X^+ = \left( \sqrt{\rho(m - \ell_m -1)} + \sqrt{(1 - \rho)(\ell_m +1)} \right)^2, \quad \tau_m(x) = \frac{x - X^+}{m^{1/3}\alpha(\rho)G(\rho, \nu_m)}.
	\end{equation}
	There exists a non-vanishing prefactor $\Pi_{m, \ell_m, \rho}(x)$ such that
	\begin{equation}
		\krav_{\ell_m +1}(x; m, \rho) = \Pi_{m, \ell_m, \rho}(x)\left[\Ai(\tau_m(x)) + O_{\rho, \varepsilon}(m^{-1/3})\right]
	\end{equation}
	uniformly for $\tau_m(x) \in [-3, 0)$, with constant independent of $\ell_m$ and $x$.
\end{lemma}

\begin{proof}
	Write $j_m = \ell_m +1$, $t = x/m$, $t_+ = X^+/m$, $s = t_+ - t$ and $K = [\varepsilon/2, 1 - \rho - \varepsilon/2]$.
	Then $\nu_m = j_m/m \in K$ for sufficiently large $m$.
	We also set
	\begin{equation}
		L_m \coloneqq \alpha(\rho)G(\rho, \nu_m),
	\end{equation}
	which is uniformly bounded above and away from zero.
	Throughout the proof, the constants implicit in the asymptotic notation may depend on $\rho$ and $\varepsilon$, but are independent of $\nu_m \in K$ and $x$ in the parameter regime considered.

	As $\tau_m(x) = -m^{2/3}s/L_m \in [-3, 0)$, we have $0 < s = O(m^{-2/3})$ uniformly in $\nu_m$.
	Further, $t_+$ is continuous as a function of $\nu_m$ and takes values in $(0, 1)$ for $\nu_m$ in $K$.
	Thus, $t$ and $\nu_m$ remain in compact subsets of $(0, 1)$.

	The gap between the turning points,
	\begin{equation}
		t_+ - t_- = 4\sqrt{\rho(1 - \rho)\nu_m(1 - \nu_m)},
	\end{equation}
	is bounded away from zero for $\nu_m \in K$.
	Together with $0 < s = O(m^{-2/3})$ this implies that $t_- < t < t_+$ for sufficiently large $m$.

	Therefore we can apply \cref{lemma:li_wong,lemma:li_wong_all_rho} above with $j=j_m$ to expand the Kravchuk polynomial in terms of Hermite polynomials and their derivatives.
	Set $u = \beta \sqrt{j_m}$ and $\xi = (\beta -2) j_m^{2/3}$.
	Provided $\abs{\xi} \leq 4$, we can now apply~\cref{lemma:olver_airy_hermite} to express the Hermite polynomials in terms of Airy functions and obtain
	\begin{equation} \label{eq:applied_lemma_to_li_wong}
		\krav_{\ell_m +1}(x; m, \rho) = E_{m, j_m}(t)e^{u^2/4}h_{j_m} \left[(a_0 + b_0)\Ai(\xi) + O\left((\abs{a_0} + \abs{b_0})m^{-1/3} + m^{-1}\right)\right].
	\end{equation}

	Here, the $O(m^{-1})$ term comes from $\mathcal{E}_{j_m}$ after factoring out $e^{u^2/4}h_{j_m}$.
	In order to prove the lemma, we thus have to show two points.
	First, we must establish that $\xi = \tau_m(x) + O(m^{-2/3})$ uniformly in $\nu_m$.
	Second, we must show that $\abs{a_0} + \abs{b_0} \leq C$ and $\abs{a_0 + b_0} \geq c > 0$ in order to be able to pull out the factor $(a_0 + b_0)$ while still controlling the remainder of the expansion.

	\emph{Matching the coordinates.}
	We first determine the behavior of $\beta$ as $s \to 0$. Writing $\beta = 2\cos \vartheta$ with $\vartheta \in (0, \pi)$, we have $z_\pm = e^{\pm \i \vartheta}$, and the phase matching condition from \cref{eq:phase_matching} above becomes
	\begin{equation} \label{eq:phase_condition_sine}
		\frac{F(w_+, t) - F(w_-, t)}{\nu_m} = -\i(2 \vartheta - \sin 2 \vartheta).
	\end{equation}

	We next determine the behavior of $f(t) \coloneqq F(w_+, t) - F(w_-, t)$ near $t_+$.
	To avoid expanding this function directly, we differentiate $f$.
	Since $w_\pm$ are saddle points of $F$, we have $\partial_w F(w_\pm, t) = 0$, and hence
	\begin{equation}
		\begin{aligned}
			f'(t) & = \partial_t F(w_+, t) - \partial_t F(w_-, t)                             \\
			      & = \log (1-w_-) - \log(1 - w_+) + \log(\sigma + w_+) - \log(\sigma + w_-).
		\end{aligned}
	\end{equation}
	We introduce
	\begin{equation}
		r_0 = \sqrt{\frac{\sigma \nu_m}{1 - \nu_m}}, \qquad Y(s) = \left(\frac{(1 + \sigma)r_0}{1- \nu_m} - \frac{(1 + \sigma)^2 s}{4(1 - \nu_m)^2} \right)^{1/2}.
	\end{equation}
	Solving the saddle point equation for $F$ and using $t = t_+ - s$, we obtain
	\begin{equation}
		w_\pm = r_0 - \frac{1 + \sigma}{2(1 - \nu_m)}s \pm \i Y(s) \sqrt{s}.
	\end{equation}
	Expanding the logarithms\footnote{For $a > 0$ and $b \in \RR$, we use $\log(a + \i b) - \log(a - \i b) = 2\i \arctan(b/a) = \frac{2\i b}{a} + O(b^3)$, where the remainder is uniform whenever $a$ is bounded away from zero.} in the expression for $f'(t)$, we obtain
	\begin{equation}
		f'(t) = 2\i Y(s)\sqrt{s} \left[\frac{1}{1 - r_0 + cs} + \frac{1}{\sigma + r_0 - cs}\right] + O(s^{3/2}),
	\end{equation}
	where $c = (1 + \sigma)/(2(1 - \nu_m))$.
	Expanding the coefficient of $\sqrt{s}$ around $s = 0$ then yields
	\begin{equation}
		f'(t) = \frac{2\i(1 + \sigma)Y(0)}{(1 - r_0)(\sigma + r_0)} \sqrt{s} + O(s^{3/2}).
	\end{equation}

	Using
	\begin{equation}
		(1 - r_0)(\sigma + r_0) = r_0\sqrt{\sigma}\gamma_{\rho}(\nu_m),
	\end{equation}
	we obtain
	\begin{equation}
		\frac{(1 +\sigma)Y(0)}{(1 - r_0)(\sigma + r_0)} = L_m^{-3/2}.
	\end{equation}
	Integrating $f'(t)$ and using $f(t_+) = 0$ therefore yields
	\begin{equation}
		f(t) = - \frac{4\i}{3}L_m^{-3/2} s^{3/2}[1 + O(s)].
	\end{equation}
	All the remainders are uniform in $\nu_m \in K$.
	Since $K$ is a compact subinterval of $(0, 1 - \rho)$, the limiting saddle points $r_0(\nu_m)$ are uniformly bounded away from $0$ and $1$.
	Consequently, for sufficiently small $s$, the real parts of $1 - w_\pm$ and $\sigma + w_\pm$ are uniformly bounded below by a positive constant.
	Moreover, $Y(s)$ is smooth with uniformly bounded derivatives for $\nu_m \in K$ and $\abs{s} \leq s_0$, where $s_0 > 0$ can be chosen independently of $\nu_m$.

	Returning to~\cref{eq:phase_condition_sine} and using the above expansion of $f(t)$, we obtain:
	\begin{equation}
		2 \vartheta - \sin 2 \vartheta = \frac{4}{3 \nu_m L_m^{3/2}} s^{3/2}[1 + O(s)].
	\end{equation}
	Since $2\vartheta - \sin 2 \vartheta = \Theta(\vartheta^3)$ for $0<\vartheta<\pi$, we obtain $\vartheta^2 = O(s)$ uniformly in $\nu_m$.
	Expanding $2\vartheta - \sin2\vartheta = \tfrac{4}{3}\vartheta^3[1 + O(\vartheta^2)]$ then yields
	\begin{equation} \label{eq:expansion_vartheta}
		\vartheta^2 = \frac{s}{\nu_m^{2/3} L_m}[1 + O(s)].
	\end{equation}
	Since $\beta = 2 \cos \vartheta$ and $\vartheta^2 = O(s)$, we obtain
	\begin{equation}
		\beta -2 = - \vartheta^2 + O(\vartheta^4) = -\frac{s}{\nu_m^{2/3}L_m} + O(s^2).
	\end{equation}
	With $j_m = m \nu_m$ and $s = O(m^{-2/3})$, it follows that
	\begin{equation}
		j_m^{2/3}(\beta -2) = -\frac{m^{2/3}s}{L_m} + O(m^{-2/3}) = \tau_m(x) + O(m^{-2/3}).
	\end{equation}
	The condition $\tau_m(x) \in [-3, 0)$ now also implies that $\abs{\xi} < 4$ for large enough $m$, as needed for the application of \cref{lemma:olver_airy_hermite}.

	\emph{Control of the coefficients.}
	We now use the coefficient relation in \cref{eq:coefficient_relation} to show that the coefficients $a_0, b_0$ remain bounded and that their leading Airy contributions do not cancel as $s \to 0$.
	Write $a_0 + b_0z_+ = P + \i Q$, with $P, Q \in \RR$.
	Using that $a_0, b_0 \in \RR$ and $z_+ = e^{\i \vartheta}$, we obtain
	\begin{equation}
		b_0 = \frac{Q}{\sin \vartheta}, \qquad a_0 = P - b_0 \cos \vartheta.
	\end{equation}

	Using \cref{eq:expansion_vartheta}, we obtain
	\begin{equation}
		\frac{z_+ - z_-}{w_+ - w_-} = \frac{\sin \vartheta}{Y(s) \sqrt{s}} = \frac{\vartheta}{\sqrt{s}}\frac{1 + O(s)}{Y(0) + O(s)} =  \frac{1}{\nu_m^{1/3}Y(0)\sqrt{L_m}}[1 + O(s)].
	\end{equation}
	Together with $w_+=r_0 + O(\sqrt{s})$ and $z_+ = 1 + O(\sqrt{s})$, the coefficient relation from \cref{eq:coefficient_relation} yields
	\begin{equation} \label{eq:expansion_coefficients}
		(a_0 + b_0z_+)^2 = D(\nu_m) + O(\sqrt{s}),
	\end{equation}
	where
	\begin{equation}
		D(\nu_m) = \frac{\nu_m^{2/3}(1 - r_0)(\sigma + r_0)}{(1 - \nu_m)r_0Y(0)\sqrt{L_m}}.
	\end{equation}

	Since $D$ is continuous and strictly positive on $K$, it is uniformly bounded above and away from zero.
	We hence have
	\begin{equation}
		P^2 + Q^2 = \abs{D(\nu_m) + O(\sqrt{s})} = O(1),
	\end{equation}
	hence there exists $C > 0$ such that $\abs{P} \leq C$.
	Taking real and imaginary parts of the expansion in \cref{eq:expansion_coefficients} yields
	\begin{equation}
		P^2 - Q^2 = D(\nu_m) + O(\sqrt{s}), \qquad 2PQ = O(\sqrt{s}).
	\end{equation}
	The first equation implies $P^2 \geq P^2 - Q^2 = D(\nu_m) + O(\sqrt{s}) \geq c > 0$ for some constant $c$.
	After dividing the second equation by $P$, it follows that $Q = O(\sqrt{s})$.
	As $\sin\vartheta = \Theta(\sqrt{s})$ uniformly in $\nu_m \in K$, it follows that $\abs{a_0} + \abs{b_0} = O(1)$.
	Finally,
	\begin{equation}
		a_0 + b_0 = P + (1 - \cos \vartheta)b_0 = P + O(s),
	\end{equation}
	hence $\abs{a_0 + b_0} \geq c' > 0$, uniformly in $\nu_m \in K$ for sufficiently small $s > 0$.

	We can now return to \cref{eq:applied_lemma_to_li_wong} and define
	\begin{equation}
		\Pi_{m, \ell_m, \rho}(x) = E_{m, j_m}(t)e^{u^2/4}h_{j_m}(a_0 + b_0)
	\end{equation}
	as a non-vanishing prefactor.
	Since $\xi = \tau_m(x) + O(m^{-2/3})$ and $\Ai'$ is bounded on a fixed compact interval containing both arguments,
	\begin{equation}
		\Ai(\xi) = \Ai(\tau_m(x)) + O(m^{-2/3}).
	\end{equation}
	Consequently,
	\begin{equation}
		\krav_{\ell_m+1}(x;m,\rho) = \Pi_{m, \ell_m, \rho}(x)\left[\Ai(\tau_m(x)) + O(m^{-1/3})\right],
	\end{equation}
	uniformly as required.
\end{proof}

\section{Comparison with existing bounds} \label[appendix]{app:levenshtein}
This appendix contains the details of the comparison in \cref{sec:comparison_bounds} of the sine lower bound with existing bounds from the literature.
Recall that \cref{thm:sine_bound} implies a $q$-dependent lower bound on the largest zero of $\krav_{k}(x; m, \rho)$ for $2 \leq q \leq k \leq m$:
\begin{equation}\label{eq:sine_lower_bound}
	x_{\max}^{(m, k, \rho)} \geq x_{\sin}^{(m, k, \rho)}(q) \coloneqq m \rho + \sqrt{\rho(1-\rho)} \lambda_{\sin}^{(m, k-1, \rho)}(q).
\end{equation}

\subsection*{Bounds involving Hermite zeros}
Throughout this section, $\eta_{k}$ denotes the largest zero of the physicists' Hermite polynomial of degree $k$.
Levenshtein~\cite[Corollary 5.20]{levenshtein1998UniversalBounds} uses this Hermite zero to express a lower bound on the largest zero of Kravchuk polynomials, for an integer $v \geq 2$ and $\rho = 1/v$:
\footnote{Levenshtein gives an upper bound on the minimum zero of $\krav_{k}(x; m, 1-\rho)$.
	Using the reflection symmetry of Kravchuk polynomials, this translates to the expression given here.}
\begin{equation} \label{eq:lev_herm_lower_bound}
	x_{\max}^{(m, k, \rho)} \geq x_{\text{Lev, Herm.}}^{(m, k, \rho)} \coloneqq m \rho  + \frac{1 - 2 \rho}{2}{\eta_k}^2 + \sqrt{2\rho(1 - \rho)(m - k + 2)}\eta_{k}.
\end{equation}
In \cref{tab:hermite_vs_sine} we report the values for evaluating Levenshtein's Hermite-based bound and the sine lower bound with optimized support size $q$ for $\rho = 1/3$ and different choices of the parameters $m$ and $k$.
One can see that no bound is stronger than the other over the whole parameter regime.
For the parameters considered, the Hermite-based bound is tighter for small values of $k/m$, while the sine-vector lower bound is tighter for larger values of $k/m$.

\begin{table}[htbp]
	\centering
	\caption{Comparison of the sine lower bound from \cref{eq:sine_lower_bound}, evaluated at the optimum support size $q_{\mathrm{best}}$, and Levenshtein's Hermite-based lower bound (\cref{eq:lev_herm_lower_bound}) on the largest Kravchuk zero for $\rho = 1/3$.
		The larger value is highlighted.
		For comparison, we also include the numerically computed maximum zeros $x_{\max}$ of the respective Kravchuk polynomials.}
	\label{tab:hermite_vs_sine}
	\begin{tabular}{cccc|cc|c}
		\toprule
		$m$ & $k$ & $k/m$ & $q_{\mathrm{best}}$ & $x_{\text{Lev, Herm.}}$ & $x_{\sin}(q_{\mathrm{best}})$ & $x_{\max}$ \\
		\midrule
		50  & 4   & 0.08  & 3                   & \textbf{24.7450}        & 24.6332                       & 24.9832    \\
		50  & 15  & 0.3   & 6                   & 38.2899                 & \textbf{38.7664}              & 39.2326    \\
		\midrule
		400 & 32  & 0.08  & 9                   & \textbf{233.1747}       & 232.9947                      & 234.2168   \\
		400 & 120 & 0.3   & 15                  & 335.1531                & \textbf{337.1215}             & 338.0112   \\
		\bottomrule
	\end{tabular}
\end{table}

Using the asymptotic expression for the maximum Hermite zeros $\eta_{k}$ given in~\cite[\S 18.16(v)]{NIST:DLMF}, one sees that the normalized Levenshtein bound asymptotically also has a leading finite-size correction of order $m^{-2/3}$.
However, this leading-order coefficient has a different parameter dependence from that of the exact Kravchuk zero, which is reproduced by our sine lower bound.

Area et al.~\cite{area2012ZerosClassical} also report Hermite-based lower bounds on the largest Kravchuk zeros which are valid for all $0 < \rho < 1$.
However, for those values of $\rho$ for which Levenshtein's bound above applies, it is a tighter lower bound than the one reported by Area et al.
We hence do not include a detailed comparison with the bound provided in~\cite{area2012ZerosClassical}.

While the Hermite-based bounds discussed above require computing the largest zero of a Hermite polynomial, our sine-vector bound is given by an explicit elementary expression.

\subsection*{Explicit bound by Levenshtein}

We compare the sine-vector lower bound from \cref{thm:sine_bound} with an explicit bound due to Levenshtein~\cite[Eq. (6.25), in Russian]{levenshtein1983BoundsPackings}, reproduced in~\cite[p.~131]{krasikov2009ZerosDiscrete}.

For $2 \leq k \leq \lfloor m/2 \rfloor$, Levenshtein gives the following lower bound on the largest zero of a symmetric Kravchuk polynomial, for which $\rho = 1/2$:
\begin{equation}
	x_{\max}^{(m, k, 1/2)} \geq x_{\mathrm{Lev, expl.}}^{(m, k, 1/2)} \coloneqq \frac{m}{2} + \sqrt{k(m-k)} - k^{1/6}\sqrt{m-k}.
\end{equation}

We show that our sine-vector construction provides a strictly stronger lower bound throughout the parameter range in which Levenshtein's inequality applies.

\begin{proposition} \label[proposition]{prop:sine_vs_levenshtein}
	Let $m \in \NN$ and $2 \leq k \leq \lfloor m/2 \rfloor$.
	Then
	\begin{equation}
		\max_{2 \leq q \leq k} x_{\sin}^{(m, k, 1/2)}(q) > x_{\mathrm{Lev, expl.}}^{(m, k, 1/2)}.
	\end{equation}
\end{proposition}
\begin{proof}
	In the symmetric case, the sine-vector bound from \cref{eq:sine_lower_bound} reads
	\begin{equation}
		x_{\sin}^{(m, k, 1/2)}(q) = \frac{m}{2} + \frac{1}{2} \cos \frac{\pi}{q+1} \left[\sqrt{(k-q+1)(m-k+q)} + \sqrt{(k-1)(m-k+2)}\right].
	\end{equation}

	For every $2 \leq q \leq k$, both square-root terms are bounded below by $\sqrt{(k-q+1)(m-k)}$.
	Hence, it suffices to find $q \in \Set{2, \dots, k}$ such that
	\begin{equation} \label{ineq:levenshtein_simplified}
		\sqrt{k-q+1}\cos \frac{\pi}{q+1} > \sqrt{k} - k^{1/6}.
	\end{equation}

	We distinguish three cases.

	\emph{Case 1: $k = 2, 3$.}
	Choosing $q = k$, the required inequality becomes $\cos \tfrac{\pi}{k+1} > \sqrt{k} - k^{1/6}$, which holds directly for both values of $k$.

	\emph{Case 2: $4\leq k \leq 33$.}
	Choose $q = 4$.
	Setting $t = k^{1/3}$, squaring~\cref{ineq:levenshtein_simplified} and noting that $\cos(\pi/5) > 4/5$ yields the sufficient condition
	\begin{equation}
		F(t) \coloneqq 9t^3 - 50t^2 + 25 t + 48 < 0.
	\end{equation}
	For $4\leq k \leq 33$, we have $t \in \left(\tfrac{11}{7}, \tfrac{13}{4}\right)$.
	On this interval, $F'(t)$ is negative, as it is convex and negative at both endpoints.
	Consequently, $F(t) < F(11/7) < 0$, as required.

	\emph{Case 3: $k \geq 34$.}
	Choose $q = \lceil 2k^{1/3} \rceil$, which satisfies $2 \leq q \leq k$.
	Using $\sqrt{1 - y} \geq 1 - y$ and $\cos x \geq 1 - x^2/2$,
	\begin{equation}
		\begin{aligned}
			\sqrt{k-q+1}\cos \frac{\pi}{q+1} & \geq \sqrt{k} - \frac{q-1}{\sqrt{k}} - \frac{\pi^2\sqrt{k}}{2(q+1)^2} \\
			                                 & > \sqrt{k} - \left(2 + \frac{\pi^2}{8} \right)k^{-1/6}                \\
			                                 & \geq \sqrt{k} - k^{1/6},
		\end{aligned}
	\end{equation}
	since $2 + \pi^2/8 < 34^{1/3}$.

	Thus, in every case, an admissible $q$ exists satisfying \cref{ineq:levenshtein_simplified}, proving the claim.
\end{proof}

We finish by examining the finite-size asymptotic behavior of the explicit bound by Levenshtein.
Set $\ell = k-1$ and $\mu = \ell /m$ as before and consider the asymptotic regime specified in \cref{eq:bounding_mu_m}.
Then, as $m \to \infty$,
\begin{equation}
	\frac{x_{\mathrm{Lev, expl.}}^{(m, k, 1/2)}}{m} = \frac{1}{2} + \sqrt{\mu(1-\mu)} - \sqrt{1 - \mu}\mu^{1/6}m^{-1/3} + O(m^{-1}).
\end{equation}

Hence, the normalized Levenshtein bound converges to the value corresponding to the semicircle law, $\tfrac{1}{2} + \sqrt{\mu(1 - \mu)}$, but the leading correction of this expansion is of order $m^{-1/3}$, which is weaker than the $m^{-2/3}$-scaling of the exact largest Kravchuk zero reproduced by the sine lower bound.

\end{document}